\documentclass[a4paper,onecolumn,10pt,unpublished]{quantumarticle}
\pdfoutput=1

\usepackage[T1]{fontenc}
\usepackage{microtype}
\usepackage{amsmath,amssymb,amsthm,mathtools}
\usepackage{mathrsfs}
\usepackage[maxbibnames=99,sortcites=true]{biblatex}
\usepackage{xcolor}
\usepackage{tikz}
\usetikzlibrary{patterns.meta}
\usepackage[hidelinks]{hyperref}
\newcommand{\vct}[1]{\boldsymbol{#1}}
\newcommand{\thetab}{\vct{\theta}}
\newcommand{\cv}{\vct{c}}

\newcommand{\Mcal}{\mathcal{M}}
\newcommand{\Ncal}{\mathcal{N}}
\newcommand{\Tcal}{\mathcal{T}}
\newcommand{\Dcal}{\mathcal{D}}
\newcommand{\Bcal}{\mathcal{B}}
\newcommand{\Hcal}{\mathcal{H}}
\newcommand{\Ccal}{\mathcal{C}}
\newcommand{\Pcal}{\mathcal{P}}

\newcommand{\RR}{\mathbb{R}}
\newcommand{\CC}{\mathbb{C}}
\newcommand{\ii}{\mathrm{i}}
\DeclareMathOperator{\Tr}{Tr} % Physical Hilbert-space trace.
\DeclareMathOperator{\tr}{tr} % Parameter-index matrix trace.
\DeclareMathOperator{\spn}{span}

\renewcommand{\Re}{\mathop{\mathrm{Re}}\nolimits}
\renewcommand{\Im}{\mathop{\mathrm{Im}}\nolimits}

\newcommand{\Lscr}{\mathscr{L}}

\newcommand{\rhoth}{\rho_{\thetab_0}}
\newcommand{\Eth}{\mathcal{L}_{\thetab_0}}
\newcommand{\IdSuper}{\mathbb{I}}
\newcommand{\Lrho}{\mathbb{L}_{\rhoth}}
\newcommand{\Rrho}{\mathbb{R}_{\rhoth}}
\newcommand{\Jrho}{\mathbb{J}_{\rhoth}}
\newcommand{\Jbeta}[1]{\Jrho^{(#1)}}
\newcommand{\Drho}{\Dcal_{\rhoth}}

\newcommand{\LR}{\Bcal(\Hcal)/{\sim_{\rhoth}}}

\newcommand{\SLD}[1]{L_{\thetab_0,#1}}
\newcommand{\RLD}[1]{\widetilde{L}_{\thetab_0,#1}}
\newcommand{\SLDdual}[1]{L_{\thetab_0}^{#1}}
\newcommand{\RLDdual}[1]{\widetilde{L}_{\thetab_0}^{\,#1}}
\newcommand{\Lbeta}[2]{L_{\thetab_0,#2}^{(#1)}}
\newcommand{\Jth}{J_{\thetab_0}}
\newcommand{\tJth}{\widetilde{J}_{\thetab_0}}
\newcommand{\Zth}{Z_{\thetab_0}}
\newcommand{\tZth}{\widetilde{Z}_{\thetab_0}}
\newcommand{\Jthbeta}[1]{\Jth^{(#1)}}

\newcommand{\Tth}{\Tcal_{\thetab_0}}
\newcommand{\tTth}{\widetilde{\Tcal}_{\thetab_0}}
\newcommand{\Hth}{H_{\thetab_0}}
\newcommand{\Hbeta}[1]{\Hth^{(#1)}}

\newcommand{\Cth}{C_{\thetab_0}}
\newcommand{\CS}{\Cth^{\mathrm{S}}}
\newcommand{\CR}{\Cth^{\mathrm{R}}}
\newcommand{\CH}{\Cth^{\mathrm{H}}}
\newcommand{\CZ}{\Cth^{\mathrm{Z}}}
\newcommand{\Cbeta}[1]{\Cth^{(#1)}}
\newcommand{\CMLD}{\Cth^{\mathrm{MLD}}}

\newcommand{\ips}[2]{\langle #1,#2\rangle_{\rhoth}^{\mathrm{S}}}
\newcommand{\ipr}[2]{\langle #1,#2\rangle_{\rhoth}^{\mathrm{R}}}
\newcommand{\ipb}[3]{\langle #2,#3\rangle_{\rhoth}^{(#1)}}
\newcommand{\nrm}[1]{\lVert #1\rVert_{\rhoth}}

\numberwithin{equation}{section}
\newtheorem{proposition}{Proposition}[section]
\newtheorem{theorem}[proposition]{Theorem}
\newtheorem{lemma}[proposition]{Lemma}
\newtheorem{corollary}[proposition]{Corollary}
\theoremstyle{definition}

\newtheorem{example}[proposition]{Example}

\title{The Holevo Cram\'er--Rao Bound for Two-Parameter Quantum Estimation}
\author{Mizuki Hamada}
\email{mizukihamada@keio.jp}
\affiliation{Faculty of Science and Technology, Keio University,
  3-14-1 Hiyoshi, Kohoku-ku, Yokohama, Kanagawa 223-8522, Japan}

\begin{document}
\normalfont % Select Latin Modern after quantumarticle loads it at document start.

\maketitle
% Preserve the accent and en dash in PDF metadata and omit the trailing author comma.
\makeatletter
\hypersetup{pdftitle={\@title},pdfauthor={Mizuki Hamada}}
\makeatother

\begin{abstract}
The Holevo Cram\'er--Rao bound plays a central role in multiparameter
quantum estimation, yet closed-form expressions for it are known only for certain
classes of statistical models.
For two-parameter quantum statistical models on finite-dimensional Hilbert
spaces, the Holevo bound is the maximum of a concave function of a single
real variable $\beta\in[-1,1]$. We express the objective function in terms
of the dual symmetric logarithmic derivatives (SLDs) and Holevo's
commutation operator.
This expression is valid for arbitrary positive definite weight matrices
and remains well defined at both endpoints $\beta=\pm1$ even for
rank-deficient states.
The objective function is affine for D-invariant models and strictly
concave otherwise. We also show that the Holevo bound
coincides with the maximum logarithmic derivative bound.
For full-rank states, we obtain a further simplification when the minimal
D-invariant extension of the SLD tangent space has dimension at most four.
In this case, the four Gram matrices formed from the dual SLDs and dual
right logarithmic derivatives suffice to evaluate the objective function
at any $\beta\in[-1,1]$.
Finally, we identify a condition under which the objective function is
at most quadratic in $\beta$, yielding a closed-form expression for the
Holevo bound at arbitrary rank.
\end{abstract}

\section{Introduction}

A central question in quantum estimation theory is how accurately one can
infer properties of a quantum state from measurement outcomes. In quantum
parametric estimation, the state is assumed to belong to a known family of
quantum states characterized by one or more unknown parameters. The precision
with which these parameters can be estimated depends on the choice of
measurement. When several parameters are estimated simultaneously,
measurements that are optimal for estimating individual parameters may be
incompatible \cite{DemkowiczEtAl20}. The Holevo Cram\'er--Rao bound
\cite{Holevo11} quantifies the resulting trade-off in precision by placing
a lower bound on the weighted mean square error.

Consider a smooth quantum statistical model on a finite-dimensional Hilbert space $\Hcal$,
\begin{equation}
  \Mcal:=\{\rho_{\thetab}:\thetab=(\theta^1,\ldots,\theta^p)^{\mathsf T}\in\Theta\},
  \qquad \Theta\subset\RR^p,
  \label{eq:model}
\end{equation}
where $\rho_{\thetab}$ is a density operator. Fix a true parameter value
$\thetab_0$ in the interior of $\Theta$ and write
$\partial_a\rhoth:=\left.\partial\rho_{\thetab}/\partial\theta^a
\right|_{\thetab=\thetab_0}$ for $a=1,\ldots,p$.
We assume that $\partial_1\rhoth,\ldots,\partial_p\rhoth$ are linearly
independent and allow $\rhoth$ to have arbitrary rank.
An estimator $(M,\widehat{\thetab})$ consists of a positive operator-valued
measure $M=(M_x)_{x\in\mathcal X}$ on a single copy of $\rho_{\thetab}$ and
a map $\widehat{\thetab}\colon\mathcal X\to\RR^p$. For simplicity, we take
$\mathcal X$ to be finite. The estimator $(M,\widehat{\thetab})$ is locally
unbiased at $\thetab_0$ if
\begin{subequations}\label{eq:local-unbiasedness}
  \begin{align}
    \sum_{x\in\mathcal X}\widehat\theta^a(x)\Tr\{\rhoth M_x\}
      &=\theta_0^a, && a=1,\ldots,p,
      \label{eq:local-unbiasedness-mean}\\
    \sum_{x\in\mathcal X}\widehat\theta^a(x)\Tr\{(\partial_b\rhoth)M_x\}
      &=\delta_b^a, && a,b=1,\ldots,p.
      \label{eq:local-unbiasedness-response}
  \end{align}
\end{subequations}
We define the mean square error (MSE) matrix $V_{\thetab_0}[M,\widehat{\thetab}]$
by its entries
\begin{equation}
  V_{\thetab_0}[M,\widehat{\thetab}]^{ab}
  :=\sum_{x\in\mathcal X}
    (\widehat\theta^a(x)-\theta_0^a)(\widehat\theta^b(x)-\theta_0^b)
    \Tr\{\rhoth M_x\},\qquad a,b=1,\ldots,p.
  \label{eq:mean-square-error-matrix}
\end{equation}
Throughout this paper, the weight matrix $W\in\RR^{p\times p}$ satisfies
$W=W^{\mathsf T}>0$. For any locally unbiased estimator, the weighted MSE
is bounded below by the Holevo bound \cite[Sec.~2.3]{DemkowiczEtAl20},
\begin{equation}
  \tr\{W V_{\thetab_0}[M,\widehat{\thetab}]\}\ge \CH[W],
  \label{eq:weighted-MSE-bound}
\end{equation}
where $\CH[W]$ is defined in Section~\ref{sec:Holevo-bound}.

The Holevo bound is at least as tight as the symmetric logarithmic derivative
(SLD) bound and, when defined, the right logarithmic derivative (RLD) bound
(Proposition~\ref{prop:bound-comparison}).
Under suitable regularity conditions, the Holevo bound is
asymptotically attainable by collective measurements on multiple copies
of the state
\cite{FujiwaraYamagata23,GutaKahn06,HayashiMatsumoto08,KahnGuta09,YamagataFujiwaraGill13,YangChiribellaHayashi19}.
Single-copy attainability fails in general \cite{ConlonLamAssad23} but holds
for quasi-classical models, in which the SLD operators commute pairwise
\cite{Matsumoto97,Suzuki19}, and for pure-state models \cite{Matsumoto02}.
It also holds for quantum Gaussian shift models on infinite-dimensional
Hilbert spaces
\cite{DemkowiczEtAl20,Holevo11}.
Evaluating $\CH[W]$ involves a constrained minimization over a $p$-tuple
of Hermitian operators. Semidefinite programming provides a numerical solution
\cite{AlbarelliFrielDatta19,BradshawLamAssad18,HayashiOuyang23}.
Analytical expressions are known only for certain classes of models.

For D-invariant models in the sense of Section~\ref{sec:invariant-reduction},
the Holevo bound reduces to the RLD bound when $\rhoth>0$
\cite[Sec.~6.7]{Holevo11}.
Following Suzuki \cite[Sec.~IV.A]{Suzuki16}, we call a model asymptotically
classical at $\thetab_0$ if the commutator of any two SLD operators has
zero expectation in the state $\rhoth$. For such models, the Holevo bound
coincides with the SLD bound \cite{RagyJarzynaDemkowicz16,Suzuki19}.
Further analytical results are available for two-parameter models.
For pure-state models, Matsumoto~\cite[Eq.~(17)]{Matsumoto02}
gave an implicit characterization of the Holevo bound for arbitrary $W$
in terms of the optimal MSE matrices, yielding a closed-form expression
when $W$ is the SLD Fisher information matrix~\cite[Eq.~(18)]{Matsumoto02}.
Suzuki \cite[Theorem~I.1]{Suzuki16} derived an explicit formula for
mixed qubit states. Yamagata \cite[Theorems~4.1 and~4.2]{Yamagata21}
subsequently extended Suzuki's formula to a class of two-parameter models
on higher-dimensional Hilbert spaces.
For $\rhoth>0$ and $W=I_2$, Sidhu \textit{et~al.}~\cite[Table~I and Theorem~3]{SidhuEtAl21}
formulated the two-parameter Holevo bound as a one-dimensional
maximization problem with objective function $\Lscr_u$.

Motivated by these results, we focus on two-parameter models ($p=2$).
To include pure-state models, we seek a one-dimensional maximization
formula for the Holevo bound that is valid for states $\rhoth$ of
\emph{arbitrary} rank and for \emph{arbitrary} weight matrices $W$.
We investigate which quantities associated with the statistical
model suffice to evaluate $\Lscr_u$ for every $u\in[0,1]$ and how the
structure of the model simplifies this objective function.
We examine how these simplifications recover known formulas and whether
they yield closed-form expressions for a broader class of models.

\subsection{Summary of Contributions}
\label{sec:summary-of-contributions}

We first express the Holevo objective in terms of Yamagata's
$\beta$-logarithmic derivative ($\beta$-LD) sesquilinear form~\cite{Yamagata21}.
This introduces a maximization over $-1\leq\beta\leq1$.
Sion's minimax theorem \cite{Sion58} allows us to minimize over the pair
of Hermitian operators before maximizing over $\beta$.
The resulting inner infimum $\Lscr_{(1-\beta)/2}$ is concave
in $\beta$, and its maximum equals $\CH[W]$ for any $W>0$ and any rank
of $\rhoth$ (Proposition~\ref{prop:weighted-scalar-duality}).\footnote{%
Yamagata~\cite[Sec.~7.3 and Corollary~2.10]{Yamagata26} derived the same
one-dimensional maximization and proved Eq.~\eqref{eq:summary-Holevo-MLD-equality} below.
The maximization also follows by specializing the general formula of
Niu \textit{et~al.}~\cite[Theorem~1]{NiuEtAl26} to two parameters.
See the Note added for a detailed comparison.}
We give the precise correspondence with Sidhu \textit{et~al.}~\cite[Eq.~(40)]{SidhuEtAl21}
after Proposition~\ref{prop:weighted-scalar-duality}.

To summarize our main contributions, let $\Tth$ denote the real linear
span of the SLD operators and $\tTth$ its minimal $\Drho$-invariant extension,
where $\Drho$ is Holevo's commutation operator \cite{Holevo77}.
We write $\Tth^\perp$ for the SLD-orthogonal complement of $\Tth$ in
$\tTth$ (see Section~\ref{sec:invariant-reduction}).
\begin{enumerate}
  \item[(i)] We derive an explicit expression for $\Lscr_{(1-\beta)/2}$
    in terms of the dual SLD operators and Holevo's commutation operator
    (Proposition~\ref{prop:dual-curve-correction}).
    This expression is well defined on the entire interval $[-1,1]$,
    \emph{even for rank-deficient states}.
    We show that
    $\Lscr_{(1-\beta)/2}$ is affine in $\beta$ if the model is D-invariant
    and strictly concave otherwise.

  \item[(ii)]
    We relate the $\beta$-LD bound $\Cbeta{\beta}[W]$ studied in
    \cite{NiuYu24,Yamagata21,YamaguchiTajima26} (see Eq.~\eqref{eq:beta-cost})
    to $\Lscr_u$, our extension of the objective function of
    Sidhu \textit{et~al.}~\cite{SidhuEtAl21}. For two-parameter models of arbitrary rank,
    we show that
    \begin{equation}
      \Cbeta{\beta}[W]
        =\max\{\Lscr_{(1-\beta)/2},\Lscr_{(1+\beta)/2}\},
        \qquad 0\leq\beta<1.
      \label{eq:summary-beta-cost-two-signs}
    \end{equation}
    Figure~\ref{fig:bounds-from-objective}(b) illustrates Eq.~\eqref{eq:summary-beta-cost-two-signs}.
    Taking the supremum of both sides over $0\leq\beta<1$ and applying
    Proposition~\ref{prop:weighted-scalar-duality}, we obtain
    \begin{equation}
      \CH[W]=\sup_{0\leq\beta<1}\Cbeta{\beta}[W].
      \label{eq:summary-Holevo-MLD-equality}
    \end{equation}
    Thus the Holevo bound coincides with the maximum logarithmic derivative
    (MLD) bound defined in Eq.~\eqref{eq:MLD-bound}
    (Theorem~\ref{thm:Holevo-MLD-equality}). This extends Yamagata's result
    \cite[Theorem~4.2]{Yamagata21} by removing the assumption that $\Tth$
    admits a three-dimensional $\Drho$-invariant extension.

  \item[(iii)] If $\Drho(\Tth^\perp)\subseteq\Tth$, then
    $\Lscr_{(1-\beta)/2}$ is at most quadratic in $\beta$.
    This yields a closed-form expression for the Holevo bound
    (Proposition~\ref{prop:weak-complement-reduction}).
    The condition holds for D-invariant models
    ($\dim_{\RR}\tTth=2$) and for all models with $\dim_{\RR}\tTth=3$
    (Corollary~\ref{cor:three-dimensional-extension}). In the latter case,
    our formula recovers Yamagata's result \cite[Theorems~4.1 and~4.2]{Yamagata21}
    when $\rhoth>0$. The condition also holds for some models with
    $\dim_{\RR}\tTth=4$, as illustrated by the amplitude-damping model
    with a Bell input in Example~\ref{ex:amplitude-damping}.
\end{enumerate}
For $\rhoth>0$ and $\dim_{\RR}\tTth\le4$, we show that the
four Gram matrices formed from the dual SLD and RLD operators
(see Eqs.~\eqref{eq:dual-Gram-matrices} and~\eqref{eq:cross-Gram-matrices})
suffice to evaluate $\Lscr_u$ for every $u\in[0,1]$
(Corollary~\ref{cor:faithful-Gram-reconstruction}).
We further characterize a second class of models for which
$\Lscr_{(1-\beta)/2}$ simplifies (Propositions~\ref{prop:full-Gram-proportionality}
and~\ref{prop:full-Gram-geometry}).
This class includes both D-invariant and
pure-state models (Corollary~\ref{cor:invariant-and-pure-reductions}).
Within this second class, the condition in (iii) holds if and only
if the model is D-invariant or asymptotically classical
(see Eq.~\eqref{eq:model-class-intersection-criterion} and Figure~\ref{fig:model-classes}).

\subsection*{Paper Organization}

Section~\ref{sec:LD-bounds} reviews logarithmic derivatives and
Cram\'er--Rao-type bounds. In Section~\ref{sec:dual-optimization},
we derive a one-dimensional maximization formula for the two-parameter
Holevo bound and give an explicit expression for the objective function.
Section~\ref{sec:explicit-reductions} shows how this function simplifies
when $\dim_{\RR}\tTth\le4$ and derives a closed-form expression for the
Holevo bound under an additional condition.
In Section~\ref{sec:applications}, we apply
these results to the joint estimation of two rotation angles in the presence
of amplitude damping.

\section{Logarithmic derivatives and Cram\'er--Rao-type bounds}
\label{sec:LD-bounds}

\subsection*{Notation}

We write $\Bcal(\Hcal)$ for the complex vector space of linear operators
on $\Hcal$ and $\Bcal(\Hcal)^{\mathrm{sa}}$ for the real subspace of
Hermitian (self-adjoint) operators. We use $\Tr$ for the trace on $\Bcal(\Hcal)$ and
$\tr$ for the trace on $\CC^{p\times p}$.
Inner products are conjugate linear in the first argument.
The Hilbert--Schmidt inner product and norm are
$\langle A,B\rangle_{\mathrm{HS}}:=\Tr\{A^\dagger B\}$ and
$\lVert A\rVert_{\mathrm{HS}}:=\sqrt{\langle A,A\rangle_{\mathrm{HS}}}$.
For $\vct{x}\in\RR^p$, we use the Euclidean norm
$\|\vct{x}\|_2:=(\sum_{i=1}^p x_i^2)^{1/2}$.
We denote the identity operator on $\Hcal$ by $I$, the $p\times p$ identity
matrix by $I_p$, and the identity superoperator on the relevant operator
space by $\IdSuper$.
For Hermitian matrices or operators $M$ and $N$ of the same size, we write
$M\geq N$ if $M-N$ is positive semidefinite and $M>N$ if it is positive definite.
We take the real and imaginary parts $\Re M$ and $\Im M$ of a matrix
entrywise.\par

\subsection{\texorpdfstring{$\beta$}{beta}-logarithmic derivatives}
\label{sec:beta-LD}

In this subsection, we define the $\beta$-logarithmic
derivative ($\beta$-LD) operators and the corresponding quantum Fisher
information matrix, following Yamagata~\cite[Eqs.~(2.13)--(2.16)]{Yamagata21}.
To accommodate rank-deficient states, including pure states, we first
introduce a linear space of operators in which the $\beta$-LD equations
have unique solutions for $|\beta|<1$.

The $\beta$-LD equations involve the left and right
multiplication superoperators $\Lrho$ and $\Rrho$ on $\Bcal(\Hcal)$,
defined by
\begin{equation}
  \Lrho(A):=\rhoth A,\qquad \Rrho(A):=A\rhoth.
  \label{eq:multiplication-maps}
\end{equation}
Following Yamagata~\cite[Eq.~(3.36)]{Yamagata21}
and Fujiwara and Yamagata~\cite[Appendix~C]{FujiwaraYamagata23},
we define an equivalence relation on $\Bcal(\Hcal)$ by
\begin{equation}
  A\sim_{\rhoth}A'
  \quad\Longleftrightarrow\quad
  A-A'\in\ker\Lrho\cap\ker\Rrho.
  \label{eq:operator-equivalence}
\end{equation}
Write $[A]$ for the class of $A$ and let $\Pi_0$ project orthogonally
onto $\ker\rhoth$. Define
\begin{equation}
  \Eth:=\{A\in\Bcal(\Hcal):\Pi_0A\Pi_0=0\},\qquad
  \Eth^{\mathrm{sa}}:=\Eth\cap\Bcal(\Hcal)^{\mathrm{sa}}.
  \label{eq:operator-space}
\end{equation}
The following map is a well-defined complex-linear isomorphism, as shown in Appendix~\ref{app:LD-superoperators}.
\begin{equation}
  \LR\ni[A]\longmapsto A-\Pi_0A\Pi_0\in\Eth.
  \label{eq:quotient-operator-isomorphism}
\end{equation}
Operator products are taken in $\Bcal(\Hcal)$.
For $\beta\in[-1,1]$, define the superoperator
\begin{equation}
  \Jbeta{\beta}:=\frac{1+\beta}{2}\Lrho+\frac{1-\beta}{2}\Rrho.
  \label{eq:beta-map-on-operators}
\end{equation}
The superoperators $\Lrho$, $\Rrho$, and $\Jbeta{\beta}$
map $\Bcal(\Hcal)$ into $\Eth$.
We use the same notation for their restrictions to $\Eth$.
For $A,B\in\Eth$, the $\beta$-LD sesquilinear form is
\begin{equation}
  \ipb{\beta}{A}{B}
  :=\Tr\{A^\dagger\Jbeta{\beta}(B)\}
  =\frac{1+\beta}{2}\Tr\{A^\dagger\rhoth B\}
   +\frac{1-\beta}{2}\Tr\{B\rhoth A^\dagger\}.
  \label{eq:beta-form}
\end{equation}
Since the superoperators $\Lrho$ and $\Rrho$ are self-adjoint with respect
to the Hilbert--Schmidt inner product, so is their real linear combination
$\Jbeta{\beta}$ in Eq.~\eqref{eq:beta-map-on-operators}, i.e.,
\begin{equation}
  \langle A,\Jbeta{\beta}(B)\rangle_{\mathrm{HS}}
  =\langle\Jbeta{\beta}(A),B\rangle_{\mathrm{HS}}
  \qquad (A,B\in\Eth).
  \label{eq:beta-map-HS-self-adjointness}
\end{equation}
The form in Eq.~\eqref{eq:beta-form} is Hermitian and positive semidefinite
for every $\beta\in[-1,1]$.\footnote{
For $\beta=1-\varepsilon$ with $0<\varepsilon\leq1$, Fujiwara and Nagaoka
\cite[proof of Theorem~5]{FujiwaraNagaoka99} use the same inner product,
logarithmic derivatives, and Fisher information matrix.}

For $A\in\Eth$, Eq.~\eqref{eq:beta-form} gives
\begin{equation}
  \begin{aligned}
    \ipb{\beta}{A}{A}
    &=\frac{1+\beta}{2}\bigl\|\sqrt{\rhoth}A\bigr\|_{\mathrm{HS}}^2
      +\frac{1-\beta}{2}\bigl\|A\sqrt{\rhoth}\bigr\|_{\mathrm{HS}}^2\\
    &\geq\frac{1-|\beta|}{2}
      \Bigl(\bigl\|\sqrt{\rhoth}A\bigr\|_{\mathrm{HS}}^2
           +\bigl\|A\sqrt{\rhoth}\bigr\|_{\mathrm{HS}}^2\Bigr).
  \end{aligned}
  \label{eq:beta-form-lower-bound}
\end{equation}
If both Hilbert--Schmidt norms vanish, then $\rhoth A=A\rhoth=0$, so
$A=\Pi_0A\Pi_0=0$ by Eq.~\eqref{eq:quotient-common-kernel} and the definition of $\Eth$.
Thus the form is positive definite on $\Eth$ for $|\beta|<1$.
If $\rhoth>0$, it is also positive definite at $\beta=\pm1$.
Whenever the form is positive definite, $\Jbeta{\beta}(A)=0$ implies
$\ipb{\beta}{A}{A}=0$ and hence $A=0$.
Since $\Eth$ is finite dimensional, $\Jbeta{\beta}$ is then invertible on $\Eth$.
In particular, for $|\beta|<1$, $\Jbeta{\beta}$ maps
$\Bcal(\Hcal)$ onto $\Eth$ (see also \cite[Eq.~(A.48)]{YamaguchiTajimaQGT26}).

In defining the $\beta$-LD operators and the associated Fisher
information matrix, we assume that $\rhoth>0$ whenever $|\beta|=1$.
Since $\partial_a\rhoth$ is Hermitian and Eq.~\eqref{eq:state-derivative-kernel} gives
$\Pi_0(\partial_a\rhoth)\Pi_0=0$, we have $\partial_a\rhoth\in\Eth^{\mathrm{sa}}$.
The unique $\beta$-LD operator is
\begin{equation}
  \Lbeta{\beta}{a}:=(\Jbeta{\beta})^{-1}(\partial_a\rhoth)\in\Eth,
  \qquad a=1,\ldots,p.
  \label{eq:beta-LD-operator}
\end{equation}
For every $A\in\Eth$, Eqs.~\eqref{eq:beta-map-HS-self-adjointness} and
\eqref{eq:beta-LD-operator} give
\begin{equation}
  \ipb{\beta}{\Lbeta{\beta}{a}}{A}
  =\overline{\ipb{\beta}{A}{\Lbeta{\beta}{a}}}
  =\overline{\Tr\{A^\dagger\Jbeta{\beta}(\Lbeta{\beta}{a})\}}
  =\overline{\Tr\{A^\dagger\partial_a\rhoth\}}
  =\Tr\{(\partial_a\rhoth)A\}.
  \label{eq:beta-LD-trace-identity}
\end{equation}
Define the $\beta$-LD Fisher information matrix by
\begin{equation}
  \Jthbeta{\beta}:=[\ipb{\beta}{\Lbeta{\beta}{a}}{\Lbeta{\beta}{b}}].
  \label{eq:beta-Fisher}
\end{equation}
Since $\partial_1\rhoth,\ldots,\partial_p\rhoth$ are linearly independent,
so are their images under $(\Jbeta{\beta})^{-1}$, and hence their Gram matrix
$\Jthbeta{\beta}$ is positive definite.
Define the dual $\beta$-LD operators in $\Eth$ by
\begin{equation}
  L_{\thetab_0}^{(\beta),a}
  :=\sum_b[(\Jthbeta{\beta})^{-1}]^{ba}\Lbeta{\beta}{b}.
  \label{eq:beta-duals}
\end{equation}
They satisfy $\ipb{\beta}{L_{\thetab_0}^{(\beta),a}}{\Lbeta{\beta}{b}}=\delta^a_b$.

\subsection{The Holevo bound}
\label{sec:Holevo-bound}

In this subsection, we define the Holevo bound $\CH[W]$ appearing in
Eq.~\eqref{eq:weighted-MSE-bound}. We largely follow the notation of
Suzuki~\cite[Eqs.~(20)--(24)]{Suzuki16}.
Write $\vec X=(X^1,\ldots,X^p)^{\mathsf T}$ and define the set
$\mathcal X_{\thetab_0}$ by
\begin{equation}
  \mathcal X_{\thetab_0}:=
  \left\{\vec X\in\bigl(\Eth^{\mathrm{sa}}\bigr)^p\,\middle|\,
    \begin{aligned}
      \Tr\{\rhoth X^a\}&=0,\\
      \Tr\{(\partial_b\rhoth)X^a\}&=\delta_b^a
    \end{aligned}
    \quad (a,b=1,\ldots,p)
  \right\}.
  \label{eq:Holevo-feasible-set}
\end{equation}

For each $\vec X\in(\Bcal(\Hcal)^{\mathrm{sa}})^p$, we define the Gram matrix $Z[\vec X]$ by its entries
\begin{equation}
  Z[\vec X]^{ab}:=\Tr\{X^a\rhoth X^b\},\qquad a,b=1,\ldots,p.
  \label{eq:Holevo-Gram}
\end{equation}
By Eq.~\eqref{eq:Holevo-restriction-identities}, replacing each
$X^a\in\Bcal(\Hcal)^{\mathrm{sa}}$ by $X^a-\Pi_0X^a\Pi_0\in\Eth^{\mathrm{sa}}$ preserves
the constraints in Eq.~\eqref{eq:Holevo-feasible-set} and the Gram matrix
$Z[\vec X]$. Thus restricting the variables to $\Eth^{\mathrm{sa}}$
preserves the Holevo bound.
Similar restrictions are used in
\cite[discussion following Eq.~(35)]{DemkowiczEtAl20} and
\cite[proof of Theorem~1]{YamaguchiTajima26}.

For a Hermitian $p\times p$ matrix $Z$, define
\begin{equation}
  \begin{split}
    h[Z\mid W]
    &:=\min_V\bigl\{\tr\{WV\}: V=V^{\mathsf T}\in\RR^{p\times p},\ V\geq Z\bigr\}\\
    &=\tr\{W\Re Z\}+\tr\bigl\{\bigl|\sqrt W\,\Im Z\,\sqrt W\bigr|\bigr\},
  \end{split}
  \label{eq:Holevo-objective}
\end{equation}
where $|M|:=(M^\dagger M)^{1/2}$.
The second equality follows from the proof of
\cite[Lemma~A.1]{Yamagata21}, which applies to any Hermitian matrix $Z$.
The first line of Eq.~\eqref{eq:Holevo-objective} gives
$h[Z\mid W]\ge h[Z'\mid W]$ whenever $Z\geq Z'$.
For $p=2$, Eq.~\eqref{eq:Holevo-objective} reduces to
\begin{equation}
  h[Z\mid W]=\tr\{W\Re Z\}+2\sqrt{\det W}\,|\Im Z^{12}|.
  \label{eq:two-parameter-objective}
\end{equation}

Taking $\mathcal X_{\thetab_0}$ as the feasible set, we define the Holevo bound by
\begin{equation}
  \CH[W]:=\inf_{\vec X\in\mathcal X_{\thetab_0}}h[Z[\vec X]\mid W].
  \label{eq:Holevo-bound}
\end{equation}
In Section~\ref{sec:invariant-reduction}, we show how to
rewrite Eq.~\eqref{eq:Holevo-bound} as an unconstrained minimization problem
without further assumptions on the model. We first introduce several other
Cram\'er--Rao-type bounds and compare them with the Holevo bound.

\subsection{Cram\'er--Rao-type bounds}
\label{sec:CR-bounds}

The SLD inner product, the RLD form, and the SLD norm on $\Eth$ are given
by Eq.~\eqref{eq:beta-form} as
\begin{subequations}\label{eq:SLD-RLD-forms}
  \begin{align}
    \ips{A}{B}
    &:=\ipb{0}{A}{B}
      =\tfrac12\Tr\{\rhoth(A^\dagger B+BA^\dagger)\},
    \label{eq:SLD-form}\\
    \ipr{A}{B}
    &:=\ipb{1}{A}{B}=\Tr\{\rhoth BA^\dagger\},
    \label{eq:RLD-form}\\
    \nrm{A}^2&:=\ips{A}{A}.
    \label{eq:SLD-norm}
  \end{align}
\end{subequations}
Both forms are well defined at every rank.
The RLD form is an inner product on $\Eth$ if and only if $\rhoth>0$.
For $\beta=0$ (SLD) and $\beta=1$ (RLD), we use the following notation for
the LD operators, Fisher information matrices, and dual LD operators.
\begin{subequations}\label{eq:SLD-RLD-data}
  \begin{align}
    \SLD{a}&:=\Lbeta{0}{a},
    &\Jth&:=\Jthbeta{0},
    &\SLDdual{a}&:=L_{\thetab_0}^{(0),a},
    \label{eq:SLD-data}\\
    \RLD{a}&:=\Lbeta{1}{a},
    &\tJth&:=\Jthbeta{1},
    &\RLDdual{a}&:=L_{\thetab_0}^{(1),a}.
    \label{eq:RLD-data}
  \end{align}
\end{subequations}
The RLD quantities in Eq.~\eqref{eq:RLD-data} are defined for $\rhoth>0$.

At $\beta=0$, Eq.~\eqref{eq:beta-map-on-operators} gives
$\Jbeta{0}(A^\dagger)=\Jbeta{0}(A)^\dagger$.
Since $\partial_a\rhoth$ is Hermitian, Eq.~\eqref{eq:beta-LD-operator} gives
\begin{equation}
  \Jbeta{0}(\SLD{a}^\dagger)
  =\Jbeta{0}(\SLD{a})^\dagger
  =\partial_a\rhoth=\Jbeta{0}(\SLD{a}).
  \label{eq:SLD-adjoint-image}
\end{equation}
Injectivity of $\Jbeta{0}$ on $\Eth$ gives $\SLD{a}^\dagger=\SLD{a}$.
For $A,B\in\Eth^{\mathrm{sa}}$, Eq.~\eqref{eq:SLD-form} gives
$\ips{A}{B}=\Re\Tr\{\rhoth AB\}$.
In particular, $\Jth$ is real, so the dual SLD operators $\SLDdual{a}$
are Hermitian by Eq.~\eqref{eq:beta-duals}.

The inverse Fisher matrices are dual Gram matrices:
\begin{subequations}\label{eq:dual-Gram-matrices}
  \begin{align}
    \Jth^{-1}
    &=[\ips{\SLDdual{a}}{\SLDdual{b}}],
    \label{eq:SLD-dual-Gram}\\
    \tJth^{-1}
    &=[\ipr{\RLDdual{a}}{\RLDdual{b}}].
    \label{eq:RLD-dual-Gram}
  \end{align}
\end{subequations}
Following Suzuki \cite[Eqs.~(16) and (17)]{Suzuki19}, define
\begin{subequations}\label{eq:cross-Gram-matrices}
  \begin{align}
    \Zth
    &:=[\ipr{\SLDdual{a}}{\SLDdual{b}}],
    \label{eq:Z-Gram}\\
    \tZth
    &:=[\ips{\RLDdual{a}}{\RLDdual{b}}].
    \label{eq:Ztilde-Gram}
  \end{align}
\end{subequations}
Here $\Zth$ is defined at every rank,
and we use Eqs.~\eqref{eq:RLD-dual-Gram} and \eqref{eq:Ztilde-Gram}
only when $\rhoth>0$.
In particular, $\Re\Zth=\Jth^{-1}$.

\begingroup\samepage
Let $\vec L:=(\SLDdual{1},\ldots,\SLDdual{p})^{\mathsf T}$ be the tuple of dual SLD operators.
We show that $\vec L\in\mathcal X_{\thetab_0}$.
Taking the trace of the SLD equation gives
$\Tr\{\rhoth\SLD{b}\}=\Tr\{\partial_b\rhoth\}=0$.
Hence Eq.~\eqref{eq:beta-duals} at $\beta=0$ gives
$\Tr\{\rhoth\SLDdual{a}\}=\sum_b[\Jth^{-1}]^{ba}\Tr\{\rhoth\SLD{b}\}=0$.
Furthermore, Eq.~\eqref{eq:beta-LD-trace-identity} at $\beta=0$ and the defining
property of the dual SLD operators give
\begin{equation}
  \Tr\{(\partial_b\rhoth)\SLDdual{a}\}
  =\ips{\SLD{b}}{\SLDdual{a}}=\delta_b^a.
  \label{eq:dual-SLD-responses}
\end{equation}
Thus $\vec L\in\mathcal X_{\thetab_0}$, and Eq.~\eqref{eq:Holevo-Gram} gives
$Z[\vec L]=\Zth$.\par
\endgroup

With $h$ as in Eq.~\eqref{eq:Holevo-objective}, define the following
bounds whenever the corresponding LD data exist.
\begin{subequations}\label{eq:reference-costs}
  \begin{align}
    \CS[W]&:=h[\Jth^{-1}\mid W]
             =\tr\{W\Jth^{-1}\},
    \label{eq:SLD-cost}\\
    \CR[W]&:=h[\tJth^{-1}\mid W],
    \label{eq:RLD-cost}\\
    \CZ[W]&:=h[\Zth\mid W],
    \label{eq:Z-cost}\\
    \Cbeta{\beta}[W]&:=h[(\Jthbeta{\beta})^{-1}\mid W].
    \label{eq:beta-cost}
  \end{align}
\end{subequations}
Thus $\CS$ and $\CZ$ are defined at every rank.
We assume $\rhoth>0$ for $\CR$ and for the endpoint values $\Cbeta{\pm1}$.
Yamagata~\cite[Eq.~(1.22)]{Yamagata21} introduced the maximum
logarithmic derivative (MLD) bound. Following Yamaguchi and Tajima~\cite[definition
preceding Eq.~(11)]{YamaguchiTajima26}, we define it for states of arbitrary rank by
\begin{equation}
  \CMLD[W]:=\sup_{0\le\beta<1}\Cbeta{\beta}[W].
  \label{eq:MLD-bound}
\end{equation}
\begin{proposition}\label{prop:bound-comparison}
For the $p$-parameter model in Eq.~\eqref{eq:model} with $\rhoth>0$,
\begin{equation}
  \CZ[W]\ge\CH[W]\ge\CMLD[W]\ge\max\{\CS[W],\CR[W]\}.
  \label{eq:bound-comparison}
\end{equation}
At arbitrary rank the same chain holds with the last term replaced by $\CS[W]$.
\end{proposition}

\begin{proof}
By Eq.~\eqref{eq:dual-SLD-responses} and $\Tr\{\rhoth\SLDdual{a}\}=0$,
$\vec L$ is feasible in Eq.~\eqref{eq:Holevo-bound}. Hence
$\CH[W]\le h[Z[\vec L]\mid W]=\CZ[W]$.
For the second inequality, see Yamagata \cite[Lemma~3.4]{Yamagata21}
and, for arbitrary rank, Yamaguchi and Tajima \cite[Eq.~(11)]{YamaguchiTajima26}.
Equation~\eqref{eq:MLD-bound} gives $\CMLD[W]\ge\Cbeta{0}[W]=\CS[W]$.
If $\rhoth>0$, continuity at $\beta=1$ also gives
$\CMLD[W]\ge\lim_{\beta\uparrow1}\Cbeta{\beta}[W]=\CR[W]$.
\end{proof}

\section{A variational formula for the two-parameter Holevo bound}
\label{sec:dual-optimization}

\subsection{Reduction to an unconstrained minimization problem}
\label{sec:invariant-reduction}

Following Yamagata \cite[Eq.~(3.2)]{Yamagata21}, define Holevo's commutation
operator \cite{Holevo77} on $\Eth$ by
\begin{equation}
  \Drho:=\frac1{\ii}(\Lrho-\Rrho)\circ(\Lrho+\Rrho)^{-1}.
  \label{eq:commutation-operator}
\end{equation}
Since $\Lrho+\Rrho=2\Jbeta{0}$ is invertible on $\Eth$, the commutation
operator in Eq.~\eqref{eq:commutation-operator} is well defined.
By Proposition~\ref{prop:commutation-SLD-properties}, $\Drho$ preserves adjoints
and is skew-adjoint with respect to the SLD inner product,
i.e., $\ips{A}{\Drho(B)}=-\ips{\Drho(A)}{B}$ for $A,B\in\Eth$.
It also satisfies $\nrm{\Drho(A)}\le\nrm{A}$ for every $A\in\Eth$.
For $A,B\in\Eth^{\mathrm{sa}}$, Proposition~\ref{prop:commutator-trace} gives
\begin{equation}
  \ips{\Drho(A)}{B}
  =\frac{\Tr\{\rhoth[A,B]\}}{2\ii}.
  \label{eq:commutation-commutator}
\end{equation}
For $A,B\in\Eth$ and $|\beta|\le1$, Proposition~\ref{prop:commutation-equation} gives
(see also \cite[Eq.~(3.4)]{Yamagata21})
\begin{subequations}\label{eq:commutation-beta-form}
  \begin{align}
    \Jbeta{\beta}
    &=\Jbeta{0}\circ(\IdSuper+\ii\beta\Drho),
    \label{eq:commutation-beta-factorization}\\
    \ipb{\beta}{A}{B}
    &=\ips{A}{(\IdSuper+\ii\beta\Drho)(B)}.
    \label{eq:commutation-beta-inner-product}
  \end{align}
\end{subequations}
The SLD tangent space is $\Tth:=\spn_{\RR}\{\SLD{1},\ldots,\SLD{p}\}$.
Its minimal $\Drho$-invariant extension is
\begin{equation}
  \tTth:=\spn_{\RR}\{\Drho^m(\SLD{a}):m\ge0,\ a=1,\ldots,p\}.
  \label{eq:minimal-invariant-extension}
\end{equation}
The model is D-invariant at $\thetab_0$ if $\Drho(\Tth)\subseteq\Tth$
\cite[Definition~3]{Suzuki19}.
Every $C\in\tTth$ is Hermitian and satisfies
$\Tr\{\rhoth C\}=0$. Indeed, by Eq.~\eqref{eq:minimal-invariant-extension},
it suffices to take $C=\Drho^m(\SLD{a})$.
Each such $C$ is Hermitian since the SLD operators are Hermitian
and $\Drho$ preserves adjoints.
For $m=0$, the SLD equation [Eq.~\eqref{eq:beta-LD-operator} at $\beta=0$]
gives $\Tr\{\rhoth\SLD{a}\}=\Tr\{\partial_a\rhoth\}=0$.
For $m\ge1$, taking the trace of Eq.~\eqref{eq:commutation-Sylvester}
with $A=\Drho^{m-1}(\SLD{a})$ gives
$\Tr\{\rhoth\Drho(A)\}=\tfrac{\ii}{2}\Tr\{A\rhoth-\rhoth A\}=0$.

Let $\Pcal$ and $\widetilde{\Pcal}$ be the SLD-orthogonal projectors onto
$\Tth$ and $\tTth$, respectively. The SLD-orthogonal complement of $\Tth$ in $\tTth$ is
\begin{equation}
  \Tth^\perp:=\{A\in\tTth:\ips{A}{B}=0\text{ for all }B\in\Tth\}.
  \label{eq:SLD-orthogonal-complement}
\end{equation}
Its SLD-orthogonal projector is $\Pcal^\perp:=\widetilde{\Pcal}-\Pcal$.
We use the same notation for the complex-linear extensions of these three
projectors from $\Eth^{\mathrm{sa}}$ to $\Eth$.

Following an idea of Holevo~\cite[Proposition~6.7.2]{Holevo11},
we restrict the minimization in Eq.~\eqref{eq:Holevo-bound} to operators
$X^a\in\tTth$. We then eliminate the constraints by decomposing each $X^a$
into its SLD-orthogonal components in $\Tth$ and $\Tth^\perp$.
For both steps, see \cite[Secs.~2.6 and~2.9]{DemkowiczEtAl20}.

\begin{proposition}\label{prop:Holevo-invariant-reduction}
For $p$ parameters and arbitrary rank,
\begin{equation}
  \CH[W]=\inf_{\vec X_\perp\in(\Tth^\perp)^p}
           h[Z[\vec L+\vec X_\perp]\mid W],
  \qquad \vec L=(\SLDdual{1},\ldots,\SLDdual{p})^{\mathsf T}.
  \label{eq:Holevo-invariant-reduction}
\end{equation}
\end{proposition}
In particular, D-invariance gives $\Tth^\perp=\{0\}$ and hence
$\CH[W]=h[\Zth\mid W]=\CZ[W]$.

\begin{proof}
We first show that
\begin{equation}
  \CH[W]=\inf_{\substack{\vec X\in(\tTth)^p\\
    \Tr\{(\partial_b\rhoth)X^a\}=\delta_b^a\ (\forall a,b)}}
    h[Z[\vec X]\mid W].
  \label{eq:Holevo-projected-infimum}
\end{equation}
If $\vec X\in\mathcal X_{\thetab_0}$, each $\widetilde{\Pcal}(X^a)$ has
zero mean, and Eq.~\eqref{eq:beta-LD-trace-identity} with $\beta=0$ gives
\begin{equation}
  \Tr\{(\partial_b\rhoth)\widetilde{\Pcal}(X^a)\}
  =\ips{\SLD{b}}{\widetilde{\Pcal}(X^a)}
  =\ips{\SLD{b}}{X^a}=\delta_b^a.
  \label{eq:projected-Holevo-responses}
\end{equation}
Thus $\widetilde{\Pcal}(\vec X):=
(\widetilde{\Pcal}(X^1),\ldots,\widetilde{\Pcal}(X^p))^{\mathsf T}$ is feasible.
Writing the Gram matrix
in Eq.~\eqref{eq:Holevo-Gram} in terms of the RLD form and applying
Eq.~\eqref{eq:commutation-beta-inner-product} at $\beta=1$ gives
\begin{equation}
  Z[\vec X]^{ab}=\ipr{X^a}{X^b}
    =\ips{X^a}{X^b}+\ii\ips{X^a}{\Drho(X^b)}.
  \label{eq:Holevo-Gram-commutation}
\end{equation}
Write $\widetilde{\Pcal}^{\perp}:=\IdSuper-\widetilde{\Pcal}$
and substitute
$\vec X=\widetilde{\Pcal}(\vec X)+\widetilde{\Pcal}^{\perp}(\vec X)$
into Eq.~\eqref{eq:Holevo-Gram-commutation}.
For the first term in Eq.~\eqref{eq:Holevo-Gram-commutation}, the cross terms
vanish by SLD-orthogonality. Thus,
\begin{equation}
  \ips{X^a}{X^b}
  =\ips{\widetilde{\Pcal}(X^a)}{\widetilde{\Pcal}(X^b)}
   +\ips{\widetilde{\Pcal}^{\perp}(X^a)}{\widetilde{\Pcal}^{\perp}(X^b)}.
  \label{eq:invariant-SLD-orthogonal-decomposition}
\end{equation}
For the second term in Eq.~\eqref{eq:Holevo-Gram-commutation},
let $A,B\in\Eth^{\mathrm{sa}}$.
The commutation operator $\Drho$ is skew-adjoint with respect to the SLD
inner product, which is symmetric on $\Eth^{\mathrm{sa}}$. Hence,
\begin{equation}
  \ips{\widetilde{\Pcal}(A)}{\Drho(\widetilde{\Pcal}^{\perp}(B))}
  =-\ips{\widetilde{\Pcal}^{\perp}(B)}{\Drho(\widetilde{\Pcal}(A))}
  =0,
  \label{eq:invariant-Gram-orthogonality}
\end{equation}
since $\Drho(\widetilde{\Pcal}(A))\in\tTth$.
Applying Eq.~\eqref{eq:invariant-Gram-orthogonality}
with $(A,B)=(X^a,X^b)$ and $(X^b,X^a)$ shows that both cross terms
involving $\Drho$ also vanish. Hence,
\begin{equation}
  Z[\vec X]=Z[\widetilde{\Pcal}(\vec X)]
            +Z[\widetilde{\Pcal}^{\perp}(\vec X)]
       \geq Z[\widetilde{\Pcal}(\vec X)].
  \label{eq:invariant-Gram-decomposition}
\end{equation}
Since every element of $\tTth$ has zero mean,
$\{\vec Y\in(\tTth)^p:\Tr\{(\partial_b\rhoth)Y^a\}=\delta_b^a\;(\forall a,b)\}
\subseteq\mathcal X_{\thetab_0}$.
For every $\vec X\in\mathcal X_{\thetab_0}$,
Eq.~\eqref{eq:invariant-Gram-decomposition} and the monotonicity of $h$
established after Eq.~\eqref{eq:Holevo-objective} therefore give
\begin{equation}
  \CH[W]
  \le \inf_{\substack{\vec Y\in(\tTth)^p\\
    \Tr\{(\partial_b\rhoth)Y^a\}=\delta_b^a\ (\forall a,b)}}
    h[Z[\vec Y]\mid W]
  \le h[Z[\widetilde{\Pcal}(\vec X)]\mid W]
  \le h[Z[\vec X]\mid W].
  \label{eq:Holevo-projection-inequalities}
\end{equation}
Taking the infimum of the rightmost term over $\vec X\in\mathcal X_{\thetab_0}$
gives $\CH[W]$, proving Eq.~\eqref{eq:Holevo-projected-infimum}.

Let $\vec X\in(\tTth)^p$ satisfy the constraints in Eq.~\eqref{eq:Holevo-projected-infimum},
and write $X^a=\Pcal(X^a)+\Pcal^\perp(X^a)$.
By Eq.~\eqref{eq:beta-LD-trace-identity} with $\beta=0$ and the
SLD-orthogonality of $\Pcal^\perp(X^a)$ to $\SLD{b}$,
\begin{equation}
  \delta_b^a=\Tr\{(\partial_b\rhoth)X^a\}
  =\ips{\SLD{b}}{X^a}
  =\ips{\SLD{b}}{\Pcal(X^a)} .
  \label{eq:Holevo-tangent-responses}
\end{equation}
By Eq.~\eqref{eq:dual-SLD-responses}, the dual SLD operators satisfy
$\ips{\SLD{b}}{\SLDdual{a}}=\delta_b^a$.
Subtracting this identity from Eq.~\eqref{eq:Holevo-tangent-responses} gives
$\ips{\SLD{b}}{\Pcal(X^a)-\SLDdual{a}}=0$ for $b=1,\ldots,p$.
Thus $\Pcal(X^a)-\SLDdual{a}\in\Tth\cap\Tth^\perp=\{0\}$, so
\begin{equation}
  \Pcal(X^a)=\SLDdual{a}.
  \label{eq:Holevo-fixed-tangent}
\end{equation}
Conversely, every $\vec X=\vec L+\vec X_\perp$ with
$\vec X_\perp\in(\Tth^\perp)^p$ satisfies the constraints.
\end{proof}

\subsection{Reduction to a one-dimensional maximization problem}
\label{sec:one-parameter-reduction}

From this point through Section~\ref{sec:applications}, we assume
that the model has two parameters ($p=2$).
Set~${\cv:=\sqrt W\,(1,\ii)^{\mathsf T}}$ and, for $\vec X=\vec L+\vec X_\perp$
in Eq.~\eqref{eq:Holevo-invariant-reduction}, define
\begin{equation}
  Y_0:=\sum_{a=1}^2c_a\SLDdual{a},\qquad
  Y_\perp:=\sum_{a=1}^2c_aX_\perp^a,\qquad
  Y:=Y_0+Y_\perp=\sum_{a=1}^2c_aX^a.
  \label{eq:weighted-encoding}
\end{equation}
Since $\Re\cv$ and $\Im\cv$ are the columns of $\sqrt W$, each pair
$(X_\perp^1,X_\perp^2)\in(\Tth^\perp)^2$ corresponds to a unique
$Y_\perp\in\Tth^\perp+\ii\Tth^\perp$, and conversely.
For any Hermitian $2\times2$ matrix $M$, the vector $\cv$ satisfies
\begin{equation}
  \cv^\dagger M\cv
  =\tr\{W\Re M\}-2\sqrt{\det W}\,\Im M^{12}.
  \label{eq:weighted-signed-contraction}
\end{equation}
Applying Eq.~\eqref{eq:weighted-signed-contraction} to $Z[\vec X]^{\mathsf T}$
and $Z[\vec X]$, respectively, gives
\begin{subequations}\label{eq:encoded-traces}
  \begin{align}
    \Tr\{Y\rhoth Y^\dagger\}
    &=\cv^\dagger Z[\vec X]^{\mathsf T}\cv
      =\tr\{W\Re Z[\vec X]\}+2\sqrt{\det W}\,\Im Z[\vec X]^{12},
    \label{eq:encoded-trace-first}\\
    \Tr\{Y^\dagger\rhoth Y\}
    &=\cv^\dagger Z[\vec X]\cv
      =\tr\{W\Re Z[\vec X]\}-2\sqrt{\det W}\,\Im Z[\vec X]^{12}.
    \label{eq:encoded-trace-second}
  \end{align}
\end{subequations}
For $0\le u\le1$, Eq.~\eqref{eq:beta-form} therefore gives
\begin{equation}
  \begin{aligned}
    \ipb{1-2u}{Y}{Y}
     &=u\Tr\{Y\rhoth Y^\dagger\}+(1-u)\Tr\{Y^\dagger\rhoth Y\}\\
     &=\tr\{W\Re Z[\vec X]\}-2(1-2u)\sqrt{\det W}\,\Im Z[\vec X]^{12}.
  \end{aligned}
  \label{eq:quadratic-beta-form}
\end{equation}
Thus $h[Z[\vec X]\mid W]=\max_{0\le u\le1}\ipb{1-2u}{Y}{Y}$.

\begin{proposition}\label{prop:weighted-scalar-duality}
At arbitrary rank,
\begin{equation}
  \CH[W]=\sup_{0\le u\le1}\Lscr_u
        =\max_{0\le u\le1}\Lscr_u=\sup_{0<u<1}\Lscr_u,
  \label{eq:weighted-scalar-duality}
\end{equation}
where, for $0\le u\le1$,
\begin{equation}
  \Lscr_u:=\inf_{Y\in Y_0+(\Tth^\perp+\ii\Tth^\perp)}\ipb{1-2u}{Y}{Y}
  =\inf_{Y_\perp\in\Tth^\perp+\ii\Tth^\perp}\ipb{1-2u}{Y_0+Y_\perp}{Y_0+Y_\perp}.
  \label{eq:dual-constrained-quadratic}
\end{equation}
The function $u\mapsto\Lscr_u$ is finite and concave on $[0,1]$.
\end{proposition}
See Appendix~\ref{app:scalar-supremum} for the proof.
For $\rhoth>0$, $W=I_2$, and $0<u<1$, $\Lscr_u$ agrees with
the lower bound of Sidhu \textit{et~al.}~\cite[Eq.~(40)]{SidhuEtAl21},
with $Q$ defined by \cite[Eqs.~(D12)--(D20)]{SidhuEtAl21}.

\begin{theorem}\label{thm:Holevo-MLD-equality}
For $p=2$ and any rank of $\rhoth$,
\begin{equation}
  \CH[W]=\CMLD[W]
  =\sup_{0\le\beta<1}\Cbeta{\beta}[W].
  \label{eq:Holevo-MLD-equality}
\end{equation}
\end{theorem}
The equality $\CH[W]=\CMLD[W]$ in Eq.~\eqref{eq:Holevo-MLD-equality}
was previously proved by Yamagata \cite[Theorem~4.2]{Yamagata21}
for full-rank states under the additional assumption that $\Tth$ admits
a three-dimensional $\Drho$-invariant extension.\footnote{%
In subsequent work, Yamagata~\cite[Corollary~2.10]{Yamagata26}
removed this assumption. See the Note added.}
Yamaguchi and Tajima~\cite[Eq.~(33)]{YamaguchiTajima26} exhibited a
three-parameter qutrit model for which the Holevo bound strictly exceeds
the MLD bound.

\begin{proof}
For $u\in[0,1]$, set $\beta:=1-2u$.
We consider $0<u<1$ at every rank and include $u=0,1$ when $\rhoth>0$.
We first show that $Y_\beta:=\sum_{a=1}^2c_aL_{\thetab_0}^{(\beta),a}$
is feasible for the infimum over $Y$ in Eq.~\eqref{eq:dual-constrained-quadratic}.
Equations~\eqref{eq:beta-LD-operator} and
\eqref{eq:commutation-beta-factorization} give
\begin{equation}
  \Lbeta{\beta}{a}=(\IdSuper+\ii\beta\Drho)^{-1}(\SLD{a})
      \in\tTth+\ii\tTth.
  \label{eq:beta-LD-invariant-extension}
\end{equation}
Indeed, $\IdSuper+\ii\beta\Drho$ maps $\tTth+\ii\tTth$ bijectively onto itself. The duals
$L_{\thetab_0}^{(\beta),a}$ belong to the same space.
Applying Eq.~\eqref{eq:beta-LD-trace-identity} at $0$ and $\beta$, we obtain
\begin{equation}
  \ips{\SLD{b}}{Y}
  =\Tr\{(\partial_b\rhoth)Y\}
  =\ipb{\beta}{\Lbeta{\beta}{b}}{Y}
  \qquad (Y\in\Eth).
  \label{eq:SLD-beta-LD-responses}
\end{equation}
Hence
\begin{equation}
  \Pcal(L_{\thetab_0}^{(\beta),a})
  =\sum_{b=1}^2\ips{\SLD{b}}{L_{\thetab_0}^{(\beta),a}}\SLDdual{b}
  =\sum_{b=1}^2\underbrace{\ipb{\beta}{\Lbeta{\beta}{b}}{L_{\thetab_0}^{(\beta),a}}}_{\delta_b^a}
    \SLDdual{b}=\SLDdual{a}.
  \label{eq:beta-dual-tangent-projection}
\end{equation}
Thus $\Pcal(Y_\beta)=\sum_{a=1}^2 c_a\SLDdual{a}=Y_0$, so
\begin{equation}
  Y_\beta=\sum_{a=1}^2c_aL_{\thetab_0}^{(\beta),a}
  \in Y_0+(\Tth^\perp+\ii\Tth^\perp).
  \label{eq:beta-norm-minimizer}
\end{equation}

We next show that $Y_\beta$ attains the infimum over $Y$ in Eq.~\eqref{eq:dual-constrained-quadratic}.
For every $Y\in Y_0+(\Tth^\perp+\ii\Tth^\perp)$,
Eq.~\eqref{eq:SLD-beta-LD-responses} gives
$\ipb{\beta}{\Lbeta{\beta}{a}}{Y-Y_\beta}=\ips{\SLD{a}}{Y-Y_\beta}=0$,
since $Y-Y_\beta$ belongs to $\Tth^\perp+\ii\Tth^\perp$.
By Eqs.~\eqref{eq:beta-duals} and \eqref{eq:beta-norm-minimizer},
$Y_\beta$ is a linear combination of the $\beta$-LD operators.
Thus $\ipb{\beta}{Y_\beta}{Y-Y_\beta}=0$, and hence
\begin{equation}
  \begin{aligned}
    \ipb{\beta}{Y}{Y}
    &=\ipb{\beta}{Y_\beta}{Y_\beta}
      +\ipb{\beta}{Y-Y_\beta}{Y-Y_\beta}\\
    &\ge\ipb{\beta}{Y_\beta}{Y_\beta}
      =\cv^\dagger(\Jthbeta{\beta})^{-1}\cv,
  \end{aligned}
  \label{eq:beta-norm-projection}
\end{equation}
with equality at $Y=Y_\beta$. Thus
\begin{equation}
  \Lscr_{(1-\beta)/2}
  =\cv^\dagger(\Jthbeta{\beta})^{-1}\cv
  =\tr\{W\Re(\Jthbeta{\beta})^{-1}\}
    -2\sqrt{\det W}\,\Im[(\Jthbeta{\beta})^{-1}]^{12},
  \label{eq:dual-inverse-Fisher}
\end{equation}
where the second equality follows from Eq.~\eqref{eq:weighted-signed-contraction}.
Taking adjoints in the LD equations gives
$\Lbeta{-\beta}{a}=(\Lbeta{\beta}{a})^\dagger$.
It then follows from Eqs.~\eqref{eq:beta-LD-trace-identity} and
\eqref{eq:beta-Fisher} that $\Jthbeta{-\beta}=\overline{\Jthbeta{\beta}}$. Therefore,
\begin{equation}
  \Cbeta{\beta}[W]
  =\max\{\Lscr_{(1-\beta)/2},\Lscr_{(1+\beta)/2}\},
  \qquad 0\le\beta<1.
  \label{eq:beta-cost-two-signs}
\end{equation}
Taking the supremum and using Eqs.~\eqref{eq:weighted-scalar-duality} and
\eqref{eq:MLD-bound} proves the theorem.
\end{proof}

\subsection{An explicit formula for the objective function \texorpdfstring{$\Lscr_u$}{L(u)}}
\label{sec:dual-curve-correction}

The operator $\ii\Pcal^\perp\circ\Drho\circ\Pcal^\perp$ is self-adjoint with
respect to the SLD inner product on $\Tth^\perp+\ii\Tth^\perp$.
As shown in the proof of Proposition~\ref{prop:dual-curve-correction},
\begin{equation}
  \operatorname{spec}(\ii\Pcal^\perp\circ\Drho\circ\Pcal^\perp)
  \subset(-1,1).
  \label{eq:complement-spectrum}
\end{equation}
Hence $\IdSuper+\ii\beta\Pcal^\perp\circ\Drho\circ\Pcal^\perp$ is invertible
on this space for $|\beta|\le1$.
For $a,b=1,2$, define
\begin{equation}
  [\Hbeta{\beta}]^{ab}
  :=\ips{(\Pcal^\perp\circ\Drho)(\SLDdual{a})}
    {(\IdSuper+\ii\beta\Pcal^\perp\circ\Drho\circ\Pcal^\perp)^{-1}
      ((\Pcal^\perp\circ\Drho)(\SLDdual{b}))}.
  \label{eq:complement-correction-Gram}
\end{equation}

\begin{proposition}\label{prop:dual-curve-correction}
At arbitrary rank, for every $|\beta|\le1$,
\begin{equation}
  \Lscr_{(1-\beta)/2}
  =\CS[W]-2\beta\sqrt{\det W}\,\Im\Zth^{12}
    -\beta^2\cv^\dagger\Hbeta{\beta}\cv.
  \label{eq:dual-curve-correction}
\end{equation}
The curve is affine if the model is D-invariant
($\Drho(\Tth)\subseteq\Tth$) and strictly concave otherwise.
\end{proposition}
For $\rhoth>0$, extend the SLD basis to a basis of $\tTth$ by
adjoining an SLD-orthonormal basis of $\Tth^\perp$.
With this choice, Yamagata's Schur complement formula
\cite[Lemma~3.3, Eq.~(3.19)]{Yamagata21} reads
\begin{equation}
  (\Jthbeta{\beta})^{-1}
  =\Jth^{-1}+\ii\beta\Im\Zth-\beta^2\Hbeta{\beta},
  \qquad 0\le\beta\le1.
  \label{eq:beta-inverse-Fisher-Schur-complement}
\end{equation}
This identity extends to $-1\le\beta<0$ by complex conjugation.
Substituting it into Eq.~\eqref{eq:dual-inverse-Fisher} gives
Eq.~\eqref{eq:dual-curve-correction} for full-rank states.
The proof below derives Eq.~\eqref{eq:dual-curve-correction} directly at
arbitrary rank without using the $\beta$-LD Fisher information matrix.
The spectral inclusion in Eq.~\eqref{eq:complement-spectrum} ensures that
the inverse in Eq.~\eqref{eq:complement-correction-Gram} exists even at
$\beta=\pm1$ for rank-deficient states.

\begin{proof}
Within this proof, write
$\Ccal:=\Pcal^\perp\circ\Drho\circ\Pcal^\perp$.
We first prove Eq.~\eqref{eq:complement-spectrum}.
Since $\ii\Ccal$ is self-adjoint with respect to the SLD inner product
and contractive in the SLD norm, its eigenvalues lie in $[-1,1]$.
Suppose $\ii\Ccal(B)=\lambda B$ with $\lambda=\pm1$ and nonzero
$B\in\Tth^\perp+\ii\Tth^\perp$. Then
$\nrm{B}=\nrm{\Ccal(B)}\le\nrm{\Drho(B)}\le\nrm{B}$.
SLD-orthogonality gives $\nrm{(\Pcal\circ\Drho)(B)}=0$, hence
$(\Pcal\circ\Drho)(B)=0$ and $\Drho(B)=\Ccal(B)=-\ii\lambda B$.
Since $\Drho$ is skew-adjoint with respect to the SLD inner product,
we obtain $\ips{B}{\Drho^m(A)}=0$ for every
$A\in\Tth$ and $m\ge0$. By Eq.~\eqref{eq:minimal-invariant-extension},
$B$ is orthogonal to $\tTth+\ii\tTth$ and hence to its subspace
$\Tth^\perp+\ii\Tth^\perp$. Since $B$ belongs to the latter, $\ips{B}{B}=0$, hence $B=0$,
a contradiction. This proves Eq.~\eqref{eq:complement-spectrum}.
For $|\beta|\le1$, the eigenvalues of $\IdSuper+\ii\beta\Ccal$ are therefore
$1+\beta\lambda>0$ for $\lambda\in\operatorname{spec}(\ii\Ccal)$.

For the dual SLD operators, we have
\begin{equation}
  \begin{aligned}
    \ipb{\beta}{\SLDdual{a}}{\SLDdual{b}}
    &=\ips{\SLDdual{a}}{\SLDdual{b}}
      +\ii\beta\ips{\SLDdual{a}}{\Drho(\SLDdual{b})}\\
    &=(1-\beta)\ips{\SLDdual{a}}{\SLDdual{b}}
      +\beta\ipr{\SLDdual{a}}{\SLDdual{b}}\\
    &=(1-\beta)[\Jth^{-1}]^{ab}+\beta\Zth^{ab}.
  \end{aligned}
  \label{eq:dual-SLD-beta-Gram}
\end{equation}
The first equality follows from Eq.~\eqref{eq:commutation-beta-inner-product},
and the second from Eq.~\eqref{eq:Holevo-Gram-commutation} with $\vec X=\vec L$.
The last equality uses the Gram matrices in Eqs.~\eqref{eq:SLD-dual-Gram} and~\eqref{eq:Z-Gram}.
The operator $Y_0$ in Eq.~\eqref{eq:weighted-encoding} therefore satisfies
\begin{equation}
  \begin{aligned}
    \ipb{\beta}{Y_0}{Y_0}
    &=(1-\beta)\cv^\dagger\Jth^{-1}\cv+\beta\cv^\dagger\Zth\cv\\
    &=(1-\beta)\CS[W]+\beta\bigl(\CS[W]-2\sqrt{\det W}\,\Im\Zth^{12}\bigr)\\
    &=\CS[W]-2\beta\sqrt{\det W}\,\Im\Zth^{12}.
  \end{aligned}
  \label{eq:fixed-tangent-beta-norm}
\end{equation}
In the second equality we used Eq.~\eqref{eq:weighted-signed-contraction} and $\Re\Zth=\Jth^{-1}$.
Set
\begin{equation}
  Y_{\perp,\beta}^{\star}:=-\ii\beta(\IdSuper+\ii\beta\Ccal)^{-1}
    \bigl((\Pcal^\perp\circ\Drho)(Y_0)\bigr).
  \label{eq:canonical-curve-minimizer}
\end{equation}
For $Y=Y_0+Y_\perp$, completing the square on $\Tth^\perp+\ii\Tth^\perp$ gives
\begin{equation}
  \begin{aligned}
    \ipb{\beta}{Y}{Y}
    ={}&\ipb{\beta}{Y_0}{Y_0}
      +2\Re\ips{\ii\beta(\Pcal^\perp\circ\Drho)(Y_0)}{Y_\perp}
      +\ips{Y_\perp}{(\IdSuper+\ii\beta\Ccal)(Y_\perp)}\\
    ={}&\ipb{\beta}{Y_0}{Y_0}-\beta^2\cv^\dagger\Hbeta{\beta}\cv
      +\ips{Y_\perp-Y_{\perp,\beta}^{\star}}
        {(\IdSuper+\ii\beta\Ccal)(Y_\perp-Y_{\perp,\beta}^{\star})}.
  \end{aligned}
  \label{eq:dual-curve-square-completion}
\end{equation}
By the spectral theorem for $\ii\Ccal$ in the SLD inner product
and Eq.~\eqref{eq:complement-spectrum}, the last term is nonnegative and vanishes
precisely at $Y_\perp=Y_{\perp,\beta}^{\star}$, including at $\beta=\pm1$.
Taking the minimum and substituting
Eq.~\eqref{eq:fixed-tangent-beta-norm} proves
Eq.~\eqref{eq:dual-curve-correction}. Whenever $Y_\beta$ is defined by
Eq.~\eqref{eq:beta-norm-minimizer}, uniqueness also
gives $Y_\beta=Y_0+Y_{\perp,\beta}^{\star}$.

Differentiating Eq.~\eqref{eq:dual-curve-correction} twice with respect to $\beta$ gives
\begin{equation}
  \frac{\mathrm{d}^2}{\mathrm{d}\beta^2}\Lscr_{(1-\beta)/2}
  =-2\ips{(\Pcal^\perp\circ\Drho)(Y_0)}
    {(\IdSuper+\ii\beta\Ccal)^{-3}
      \bigl((\Pcal^\perp\circ\Drho)(Y_0)\bigr)}.
  \label{eq:dual-curve-second-derivative}
\end{equation}
By Eq.~\eqref{eq:complement-spectrum}, the eigenvalues of
$(\IdSuper+\ii\beta\Ccal)^{-3}$ are $(1+\beta\lambda)^{-3}>0$ for
$\lambda\in\operatorname{spec}(\ii\Ccal)$.
Thus the second derivative is strictly negative and
$\beta\mapsto\Lscr_{(1-\beta)/2}$ is strictly concave unless
$(\Pcal^\perp\circ\Drho)(Y_0)=0$, in which case the curve is affine.
The curve is therefore affine if and only if $\Tth$ is $\Drho$-invariant, since
\begin{equation}
  (\Pcal^\perp\circ\Drho)(Y_0)=0
  \quad\Longleftrightarrow\quad
  (\Pcal^\perp\circ\Drho)(\Tth)=\{0\}
  \quad\Longleftrightarrow\quad
  \Drho(\Tth)\subseteq\Tth.
  \label{eq:dual-curve-affine-condition}
\end{equation}
For the first equivalence, $\Pcal^\perp\circ\Drho$ preserves adjoints, and
$(Y_0+Y_0^\dagger)/2$ and $(Y_0-Y_0^\dagger)/(2\ii)$ span $\Tth$
because $\Re\cv$ and $\Im\cv$ are linearly independent over $\RR$.
\end{proof}

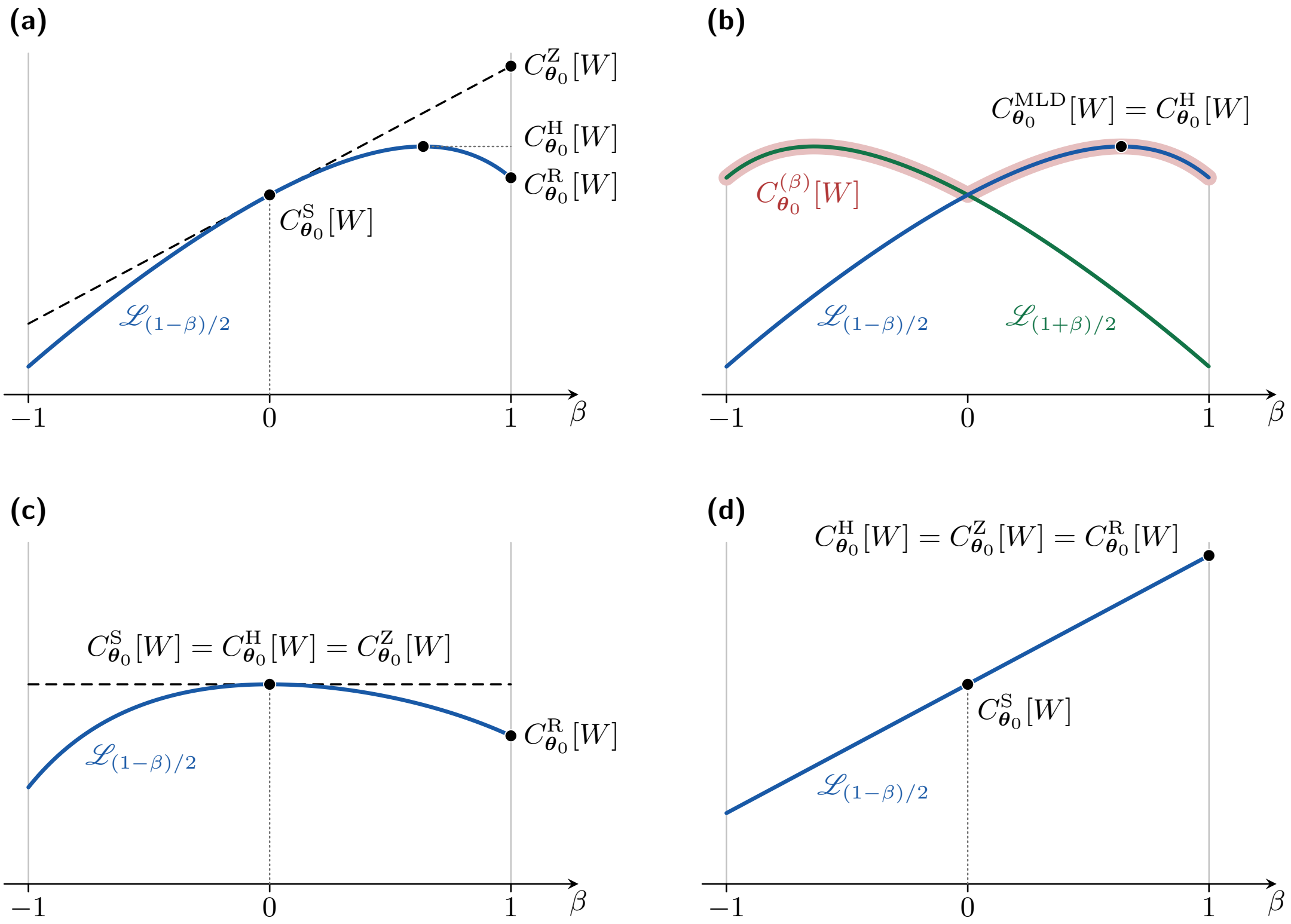
\begin{figure}[!htb]
  \centering
  % All four panels use the same coordinates. The horizontal baseline is not a zero level.
\begin{tikzpicture}[
  x=.178\linewidth, y=.095\linewidth,
  font=\small, inner sep=2pt, outer sep=0pt,
  line cap=round, line join=round, >=stealth,
  declare function={
    boundcurve(\b)=2+\b-\b*\b*(.45+.20*\b)/(1-.25*\b*\b);
    flatcurve(\b)=2-\b*\b*(.45-.15*\b)/(1-.25*\b*\b);
  },
  objective/.style={draw=boundblue, line width=1.25pt},
  mirror/.style={draw=boundgreen, line width=1.25pt},
  envelope/.style={draw=boundred!32, line width=5pt},
  tangent/.style={draw=black, line width=.65pt, dash pattern=on 3.2pt off 2.4pt},
  guide/.style={draw=black!55, line width=.45pt, densely dotted},
  marker/.style={fill=black, draw=white, line width=.35pt},
  samples=101, variable=\x, domain=-1:1
]
  \definecolor{boundblue}{HTML}{1959A6}
  \definecolor{boundgreen}{HTML}{127447}
  \definecolor{boundred}{HTML}{B13636}
  \newcommand{\boundaxes}[2][3.1]{%
    \node[inner sep=0pt,font=\small\sffamily\bfseries]
      at (-1,3.34) {#2};
    \foreach \b in {-1,1}
      \draw[black!24,line width=.45pt] (\b,.45) -- (\b,#1);
    \draw[->,line width=.5pt] (-1.1,.45) -- (1.28,.45) node[below] {$\beta$};
    \foreach \b in {-1,0,1}
      \draw[line width=.5pt] (\b,.45) -- ++(0,-.06) node[below] {$\b$};
  }
  % The positive root of boundcurve'(beta) in (0,1).
  \def\peakbeta{0.636486}
  \pgfmathsetmacro{\peakvalue}{boundcurve(\peakbeta)}
  \pgfmathsetmacro{\rightvalue}{boundcurve(1)}

  \begin{scope}
    \boundaxes{(a)}
    \draw[guide] (0,.45) -- (0,2);
    \draw[tangent] (-1,1) -- (1,3);
    \draw[objective] plot (\x,{boundcurve(\x)});
    \node[boundblue] at (-.39,1.03) {$\Lscr_{(1-\beta)/2}$};
    \draw[guide] (\peakbeta,\peakvalue) -- (1,\peakvalue);
    \path[marker] (0,2) circle (1.9pt) node[below right=1pt] {$\CS[W]$};
    \path[marker] (1,3) circle (1.9pt) node[right=2pt] {$\CZ[W]$};
    \path[marker] (\peakbeta,\peakvalue) circle (1.9pt);
    \node[right=2pt,yshift=2.6pt] at (1,\peakvalue) {$\CH[W]$};
    \path[marker] (1,\rightvalue) circle (1.9pt) node[right=2pt,yshift=-2.6pt] {$\CR[W]$};
  \end{scope}

  \begin{scope}[xshift=.515\linewidth]
    \boundaxes[\rightvalue]{(b)}
    % The shaded stroke lies behind the two curves, so both branches remain visible.
    \draw[envelope] plot[domain=-1:0] (\x,{boundcurve(-\x)})
                  -- plot[domain=0:1] (\x,{boundcurve(\x)});
    \draw[mirror] plot (\x,{boundcurve(-\x)});
    \draw[objective] plot (\x,{boundcurve(\x)});
    \node[boundblue] at (-.39,1.03) {$\Lscr_{(1-\beta)/2}$};
    \node[boundgreen] at (.39,1.03) {$\Lscr_{(1+\beta)/2}$};
    \node[boundred] at (-.66,2.01) {$\Cbeta{\beta}[W]$};
    \path[marker] (\peakbeta,\peakvalue) circle (1.9pt)
      node[above=4pt] {$\CMLD[W]=\CH[W]$};
  \end{scope}

  \begin{scope}[shift={(0,-3.8)}]
    \boundaxes{(c)}
    \draw[guide] (0,.45) -- (0,2);
    \draw[tangent] (-1,2) -- (1,2);
    \draw[objective] plot (\x,{flatcurve(\x)});
    \node[boundblue] at (-.53,1.42) {$\Lscr_{(1-\beta)/2}$};
    \path[marker] (0,2) circle (1.9pt) node[above=4pt] {$\CS[W]=\CH[W]=\CZ[W]$};
    \path[marker] (1,{flatcurve(1)}) circle (1.9pt) node[right=2pt] {$\CR[W]$};
  \end{scope}

  \begin{scope}[xshift=.515\linewidth,shift={(0,-3.8)}]
    \boundaxes{(d)}
    \draw[guide] (0,.45) -- (0,2);
    \draw[objective] (-1,1) -- (1,3);
    \node[boundblue] at (-.39,1.19) {$\Lscr_{(1-\beta)/2}$};
    \path[marker] (0,2) circle (1.9pt) node[below right=1pt] {$\CS[W]$};
    \path[marker] (1,3) circle (1.9pt)
      node[above left=1pt,xshift=-6pt,yshift=-3pt] {$\CH[W]=\CZ[W]=\CR[W]$};
  \end{scope}
\end{tikzpicture}%
  \caption{%
    Schematic plots of $\Lscr_{(1-\beta)/2}$ for two-parameter models.
    We assume $\rhoth>0$ for $\CR[W]$ and the endpoint values of $\Cbeta{\beta}[W]$.
    (a) The four bounds can be read off from the blue curve and its dashed tangent
    at $\beta=0$, giving $\CZ[W]\ge\CH[W]\ge\max\{\CS[W],\CR[W]\}$.
    (b) The shaded band marks the upper envelope $\Cbeta{\beta}[W]$ of
    $\Lscr_{(1-\beta)/2}$ (blue) and its reflection $\Lscr_{(1+\beta)/2}$ (green).
    Its supremum over
    $0\le\beta<1$ equals the maximum of the blue curve, illustrating $\CH[W]=\CMLD[W]$.
    (c) For an asymptotically classical model, $\CS[W]=\CH[W]=\CZ[W]\ge\CR[W]$.
    (d) For a D-invariant model, $\CH[W]=\CZ[W]=\CR[W]\ge\CS[W]$.}
  \label{fig:bounds-from-objective}
\end{figure}

Figure~\ref{fig:bounds-from-objective} illustrates how several bounds can be read off
from the graph of $\beta\mapsto\Lscr_{(1-\beta)/2}$. We assume $\rhoth>0$ whenever
the RLD bound appears.
In Figure~\ref{fig:bounds-from-objective}(a), the value of the blue curve at
$\beta=0$ is $\Lscr_{1/2}=\CS[W]$ by Eq.~\eqref{eq:dual-curve-correction}.
Differentiating the same equation at $\beta=0$ gives the affine function
$\CS[W]-2\beta\sqrt{\det W}\,\Im\Zth^{12}$ representing the tangent line.
Since Eqs.~\eqref{eq:Z-cost} and \eqref{eq:two-parameter-objective} give
$\CZ[W]=\CS[W]+2\sqrt{\det W}\,|\Im\Zth^{12}|$, the larger of the two endpoint
values of the tangent line is $\CZ[W]$.
For $\rhoth>0$, Eq.~\eqref{eq:beta-cost-two-signs} extends to $\beta=1$, so the
larger of the two endpoint values of the curve is $\CR[W]$.
The maximum of the curve is $\CH[W]$ by Eq.~\eqref{eq:weighted-scalar-duality}.
By concavity, the curve lies on or below its tangent. Comparing the maximum of
the curve with that of the tangent and with the values of the curve at
$\beta=0,\pm1$ gives $\CZ[W]\ge\CH[W]\ge\max\{\CS[W],\CR[W]\}$.

In Figure~\ref{fig:bounds-from-objective}(b), Eq.~\eqref{eq:beta-cost-two-signs}
identifies $\Cbeta{\beta}[W]$ for $0\le\beta<1$ with the upper envelope of
the curve $\Lscr_{(1-\beta)/2}$ (blue) and its reflection about $\beta=0$,
$\Lscr_{(1+\beta)/2}$ (green).
By Eq.~\eqref{eq:MLD-bound}, $\CMLD[W]$ is the supremum of this envelope over
$0\le\beta<1$. By Eq.~\eqref{eq:weighted-scalar-duality}, this supremum equals
the maximum of the blue curve over $[-1,1]$, illustrating
Theorem~\ref{thm:Holevo-MLD-equality}. Together, panels (a) and (b) recover
Eq.~\eqref{eq:bound-comparison} for two-parameter models.

Figure~\ref{fig:bounds-from-objective}(c) shows the curve for an asymptotically
classical model. Following Suzuki~\cite[Sec.~IV.A]{Suzuki16}, we call a model
asymptotically classical at $\thetab_0$ if
\begin{equation}
  \Tr\{\rhoth[\SLD{a},\SLD{b}]\}=0
  \qquad\text{for all }a,b.
  \label{eq:asymptotic-classicality}
\end{equation}
The SLD operators and their duals each form a basis of $\Tth$.
By bilinearity of the commutator, Eq.~\eqref{eq:asymptotic-classicality}
holds if and only if the same condition holds for the dual SLD operators.
By Eq.~\eqref{eq:Z-Gram},
$\Im\Zth^{ab}=\Tr\{\rhoth[\SLDdual{b},\SLDdual{a}]\}/(2\ii)$.
Thus the model is asymptotically classical if and only if $\Im\Zth=0$,
which is equivalent to $\Im\Zth^{12}=0$ for $p=2$.
For an asymptotically classical model, Eq.~\eqref{eq:dual-curve-correction} reduces to
$\Lscr_{(1-\beta)/2}=\CS[W]-\beta^2\cv^\dagger\Hbeta{\beta}\cv$.
The tangent at $\beta=0$ is horizontal, so concavity implies that the curve
attains its maximum there. We recover
$\CS[W]=\CH[W]=\CZ[W]\ge\CR[W]$ \cite{RagyJarzynaDemkowicz16,Suzuki19}.

For a D-invariant model, as in Figure~\ref{fig:bounds-from-objective}(d),
Proposition~\ref{prop:dual-curve-correction} gives
$\Lscr_{(1-\beta)/2}=\CS[W]-2\beta\sqrt{\det W}\,\Im\Zth^{12}$.
The curve coincides with its tangent at $\beta=0$, so we recover
$\CH[W]=\CZ[W]=\CR[W]\ge\CS[W]$ \cite{AlbarelliTsangDatta20,Suzuki19}.

\section{The Holevo bound when \texorpdfstring{$\dim_{\RR}\tTth\le4$}{the minimal D-invariant extension has dimension at most four}}
\label{sec:explicit-reductions}

\subsection{Relations among the Gram matrices}
\label{sec:reduction-preliminaries}
Suzuki~\cite{Suzuki19} studied the relations among the four Gram matrices
formed from the dual SLD and RLD operators in Eqs.~\eqref{eq:dual-Gram-matrices} and~\eqref{eq:cross-Gram-matrices}.
For full-rank states, we express differences between these matrices in terms of the value and derivative
at $\beta=1$ of the Gram matrix $\Hbeta{\beta}$ introduced in Eq.~\eqref{eq:complement-correction-Gram}.
We use these identities in Section~\ref{sec:low-dimensional-reductions}
to evaluate the objective function for the Holevo bound when $\dim_{\RR}\tTth\le4$.

For a superoperator $\mathcal A$ on $\tTth$, use the induced SLD norm
\begin{equation}
  \|\mathcal A\|_{\rhoth}
  :=\sup_{X\in\tTth\setminus\{0\}}
    \frac{\nrm{\mathcal A(X)}}{\nrm{X}}.
  \label{eq:induced-operator-norm}
\end{equation}
Define
\begin{subequations}\label{eq:geometric-norm-parameters}
  \begin{align}
    R &:= \|\Pcal\circ\Drho\circ\Pcal\|_{\rhoth},
    \label{eq:tangent-compression-norm}\\
    R^\perp &:= \|\Pcal^\perp\circ\Drho\circ\Pcal^\perp\|_{\rhoth},
    \label{eq:complement-compression-norm}\\
    R_0 &:= \|\Drho\circ\Pcal\|_{\rhoth}.
    \label{eq:tangent-action-norm}
  \end{align}
\end{subequations}
The quantity $R$ coincides with the quantumness introduced by
Carollo \textit{et~al.}~\cite[Eq.~(9)]{CarolloEtAl19}.
Contractivity of $\Drho$ and SLD-orthogonality of the projectors give
$R,R^\perp,R_0\in[0,1]$.

\begin{lemma}\label{lem:geometric-norm-relations}
One has
\begin{align}
  R&=\sqrt{\det\Jth}\,|\Im\Zth^{12}|,
  \label{eq:tangent-compression-Gram}\\
  (\Pcal\circ\Drho\circ\Pcal)^2\big|_{\Tth}&=-R^2\IdSuper.
  \label{eq:tangent-compression-square}
\end{align}
Furthermore,
\begin{equation}
  0\le R\le R_0\le1,\qquad 0\le R^\perp<1.
  \label{eq:geometric-norm-bounds}
\end{equation}
\end{lemma}

\begin{proof}
For nonzero $X\in\tTth$, SLD-orthogonality gives
$\nrm{\Pcal(X)}\le\nrm{X}$. If $\Pcal(X)\ne0$, taking $Y=\Pcal(X)$
in the supremum over $\Tth$ gives
\begin{equation}
  \begin{split}
    R&\ge\sup_{Y\in\Tth\setminus\{0\}}
      \frac{\nrm{(\Pcal\circ\Drho\circ\Pcal)(Y)}}{\nrm{Y}}\\
     &\ge\frac{\nrm{(\Pcal\circ\Drho\circ\Pcal)(X)}}{\nrm{\Pcal(X)}}
      \ge\frac{\nrm{(\Pcal\circ\Drho\circ\Pcal)(X)}}{\nrm{X}}.
  \end{split}
  \label{eq:tangent-norm-restriction}
\end{equation}
If $\Pcal(X)=0$, the rightmost fraction in Eq.~\eqref{eq:tangent-norm-restriction}
is zero, so the inequalities still hold with the fraction having denominator
$\nrm{\Pcal(X)}$ omitted. Taking the supremum over $X\in\tTth\setminus\{0\}$
therefore shows that the supremum over $\Tth\setminus\{0\}$ equals $R$.
Similarly, the supremum defining $R_0$ may be restricted to
$\Tth\setminus\{0\}$. If the model is D-invariant, then $\Tth^\perp=\{0\}$
and $\Pcal^\perp=0$, so $R^\perp=0$. Otherwise, the same argument allows
us to restrict the supremum defining $R^\perp$ to $\Tth^\perp\setminus\{0\}$.

Define $(e_1,e_2):=(\SLDdual{1},\SLDdual{2})\Jth^{1/2}$,
i.e., $e_i=\sum_{a=1}^2[\Jth^{1/2}]_{ai}\SLDdual{a}$ for $i=1,2$.
Then $e_1,e_2$ form an SLD-orthonormal basis of $\Tth$. In this basis, let
$M\in\RR^{2\times2}$ represent $\Pcal\circ\Drho\circ\Pcal$, with entries
$M_{ij}:=\ips{e_i}{(\Pcal\circ\Drho\circ\Pcal)(e_j)}
=\ips{e_i}{\Drho(e_j)}$.
By Eqs.~\eqref{eq:Z-Gram} and \eqref{eq:commutation-commutator},
\begin{equation}
  [\Im\Zth]^{ab}
  =\frac{\Tr\{\rhoth[\SLDdual{b},\SLDdual{a}]\}}{2\ii}
  =\ips{\Drho(\SLDdual{b})}{\SLDdual{a}}.
  \label{eq:dual-SLD-commutator}
\end{equation}
Hence
\begin{equation}
  M=\Jth^{1/2}
    [\ips{\SLDdual{a}}{\Drho(\SLDdual{b})}]\Jth^{1/2}
   =\Im\Zth^{12}\sqrt{\det\Jth}
    \begin{pmatrix}0&1\\-1&0\end{pmatrix},
  \label{eq:tangent-compression-matrix}
\end{equation}
where we used the identity
$B^{\mathsf T}\bigl(\begin{smallmatrix}0&1\\-1&0\end{smallmatrix}\bigr)B
=(\det B)\bigl(\begin{smallmatrix}0&1\\-1&0\end{smallmatrix}\bigr)$
for $B\in\RR^{2\times2}$.
For $X\in\Tth$, write $X=(e_1,e_2)\vct{x}=\sum_i x_i e_i$ with
$\vct{x}\in\RR^2$.
By the definition of $M$, we have
${(\Pcal\circ\Drho\circ\Pcal)(X)=(e_1,e_2)M\vct{x}}$.
SLD-orthonormality then gives
\begin{equation}
  R=\sup_{\vct{x}\in\RR^2\setminus\{\vct{0}\}}
      \frac{\|M\vct{x}\|_2}{\|\vct{x}\|_2}=|M_{12}|,
  \qquad M^2=-R^2I_2.
  \label{eq:tangent-matrix-norm}
\end{equation}
This proves Eqs.~\eqref{eq:tangent-compression-Gram} and
\eqref{eq:tangent-compression-square}.

For $X\in\Tth$, SLD-orthogonal decomposition and
Eq.~\eqref{eq:tangent-compression-square} give
\begin{equation}
  \nrm{\Drho(X)}^2
  =R^2\nrm{X}^2+\nrm{(\Pcal^\perp\circ\Drho)(X)}^2.
  \label{eq:tangent-action-decomposition}
\end{equation}
Dividing both sides by $\nrm{X}^2$ and taking the supremum over
$X\in\Tth\setminus\{0\}$ gives
\begin{equation}
  R_0^2
  =R^2+\|\Pcal^\perp\circ\Drho\circ\Pcal\|_{\rhoth}^2.
  \label{eq:tangent-complement-coupling}
\end{equation}
Thus $0\le R\le R_0\le1$. The bound $R^\perp<1$ follows from
the spectral condition in Eq.~\eqref{eq:complement-spectrum}.
\end{proof}

Equations~\eqref{eq:tangent-complement-coupling} and
\eqref{eq:complement-correction-Gram} give the following characterizations of D-invariance:
\begin{equation}
  \Hbeta{1}=0
  \ \Longleftrightarrow\ R_0=R
  \ \Longleftrightarrow\ \Drho(\Tth)\subseteq\Tth.
  \label{eq:correction-zero-invariance}
\end{equation}

\begin{lemma}\label{lem:faithful-endpoint-Grams}
For $\rhoth>0$,
\begin{subequations}\label{eq:faithful-endpoint-Grams}
  \begin{align}
    \Zth-\tJth^{-1}&=\Hbeta{1},
    \label{eq:RLD-endpoint-correction}\\
    \tZth-\Jth^{-1}
    &=\Hbeta{1}
      +\left.\frac{\mathrm{d}}{\mathrm{d}\beta}\Hbeta{\beta}\right|_{\beta=1}.
    \label{eq:SLD-endpoint-correction}
  \end{align}
\end{subequations}
\end{lemma}

\begin{proof}
Within this proof write $\Ccal:=\Pcal^\perp\circ\Drho\circ\Pcal^\perp$.
For $|\beta|\le1$, Eqs.~\eqref{eq:beta-duals} and \eqref{eq:beta-LD-invariant-extension} give
$(\IdSuper+\ii\beta\Drho)(L_{\thetab_0}^{(\beta),a})\in\Tth+\ii\Tth$.
Applying the projector $\Pcal^\perp$ therefore gives
$\Pcal^\perp\bigl((\IdSuper+\ii\beta\Drho)(L_{\thetab_0}^{(\beta),a})\bigr)=0$.
By Eq.~\eqref{eq:beta-dual-tangent-projection},
$\SLDdual{a}-L_{\thetab_0}^{(\beta),a}$ belongs to $\Tth^\perp+\ii\Tth^\perp$. Thus,
\begin{equation}
  \begin{aligned}
    (\IdSuper+\ii\beta\Ccal)(\SLDdual{a}-L_{\thetab_0}^{(\beta),a})
    &=\Pcal^\perp\bigl((\IdSuper+\ii\beta\Drho)(\SLDdual{a}-L_{\thetab_0}^{(\beta),a})\bigr)\\
    &=\Pcal^\perp\bigl((\IdSuper+\ii\beta\Drho)(\SLDdual{a})\bigr)\\
    &=\ii\beta(\Pcal^\perp\circ\Drho)(\SLDdual{a}).
  \end{aligned}
  \label{eq:projected-beta-dual-residual}
\end{equation}
Applying $(\IdSuper+\ii\beta\Ccal)^{-1}$ to both sides of
Eq.~\eqref{eq:projected-beta-dual-residual} gives
\begin{equation}
  \SLDdual{a}-L_{\thetab_0}^{(\beta),a}
  =\ii\beta(\IdSuper+\ii\beta\Ccal)^{-1}(V^a),
  \label{eq:beta-dual-residual}
\end{equation}
where $V^a:=(\Pcal^\perp\circ\Drho)(\SLDdual{a})$.
For $A,B\in\Tth^\perp+\ii\Tth^\perp$, Eq.~\eqref{eq:commutation-beta-inner-product}
gives $\ipb{\beta}{A}{B}=\ips{A}{(\IdSuper+\ii\beta\Ccal)(B)}$.
Since $(\IdSuper+\ii\beta\Ccal)^{-1}$ is self-adjoint
with respect to the SLD inner product,
\begin{equation}
  [\ipb{\beta}{\SLDdual{a}-L_{\thetab_0}^{(\beta),a}}
    {\SLDdual{b}-L_{\thetab_0}^{(\beta),b}}]
  =\beta^2[\ips{V^a}{(\IdSuper+\ii\beta\Ccal)^{-1}(V^b)}]
  =\beta^2\Hbeta{\beta}.
  \label{eq:beta-dual-residual-Gram}
\end{equation}
The SLD Gram matrix similarly satisfies
\begin{equation}
  \begin{aligned}
    [\ips{\SLDdual{a}-L_{\thetab_0}^{(\beta),a}}
      {\SLDdual{b}-L_{\thetab_0}^{(\beta),b}}]
    &=\beta^2[\ips{V^a}{(\IdSuper+\ii\beta\Ccal)^{-2}(V^b)}]\\
    &=\beta^2[\ips{V^a}
      {\frac{\mathrm{d}}{\mathrm{d}\beta}[\beta(\IdSuper+\ii\beta\Ccal)^{-1}](V^b)}]\\
    &=\beta^2\frac{\mathrm{d}}{\mathrm{d}\beta}[\beta\Hbeta{\beta}].
  \end{aligned}
  \label{eq:SLD-dual-residual-Gram}
\end{equation}
Applying Eq.~\eqref{eq:beta-LD-trace-identity} at $0$ and $\beta$, we obtain
\begin{equation}
  \begin{aligned}
    \ipb{\beta}{\Lbeta{\beta}{a}}{\SLDdual{b}-L_{\thetab_0}^{(\beta),b}}
    &=\ips{\SLD{a}}{\SLDdual{b}-L_{\thetab_0}^{(\beta),b}}\\
    &=\Tr\{(\partial_a\rhoth)(\SLDdual{b}-L_{\thetab_0}^{(\beta),b})\}\\
    &=\delta_a^b-\delta_a^b=0.
  \end{aligned}
  \label{eq:beta-dual-residual-orthogonality}
\end{equation}
In particular, setting $\beta=1$ and using Eq.~\eqref{eq:beta-duals} gives
$\ipr{\RLDdual{a}}{\SLDdual{b}-\RLDdual{b}}
=\ips{\SLDdual{a}}{\SLDdual{b}-\RLDdual{b}}=0$.
By orthogonality and the definitions in Eqs.~\eqref{eq:dual-Gram-matrices}
and \eqref{eq:cross-Gram-matrices}, we obtain
\begin{subequations}\label{eq:faithful-residual-Grams}
  \begin{align}
    [\ipr{\SLDdual{a}-\RLDdual{a}}{\SLDdual{b}-\RLDdual{b}}]
    &=\Zth-\tJth^{-1},
    \label{eq:RLD-residual-Gram-identification}\\
    [\ips{\SLDdual{a}-\RLDdual{a}}{\SLDdual{b}-\RLDdual{b}}]
    &=\tZth-\Jth^{-1}.
    \label{eq:SLD-residual-Gram-identification}
  \end{align}
\end{subequations}
See also \cite[Lemmas~3 and~4]{Suzuki19}.
Evaluating Eqs.~\eqref{eq:beta-dual-residual-Gram} and \eqref{eq:SLD-dual-residual-Gram}
at $\beta=1$ now proves Eq.~\eqref{eq:faithful-endpoint-Grams}.
\end{proof}

\subsection{Simplifications of the objective function}
\label{sec:low-dimensional-reductions}

Proposition~\ref{prop:dual-curve-correction} gives an explicit
expression for the objective function $\Lscr_{(1-\beta)/2}$ in the one-dimensional
maximization problem for the Holevo bound. Since the first two terms in
Eq.~\eqref{eq:dual-curve-correction} are affine in $\beta$, we focus on the
matrix $\Hbeta{\beta}$. In this subsection, we investigate how the structure
of the statistical model simplifies $\Hbeta{\beta}$ and hence the objective
function. We first consider models with $\dim_{\RR}\tTth\le4$, for which
$\dim_{\RR}\Tth^\perp\le2$.

\begin{proposition}\label{prop:four-dimensional-reconstruction}
If $\dim_{\RR}\tTth\le4$, then, for $|\beta|\le1$,
\begin{equation}
  \Hbeta{\beta}
  =\frac{1-(R^\perp)^2}{1-\beta^2(R^\perp)^2}
    (\Re\Hbeta{1}+\ii\beta\Im\Hbeta{1}).
  \label{eq:four-dimensional-correction}
\end{equation}
If additionally $\Hbeta{0}>0$, then
\begin{equation}
  R^\perp
  =\frac{|\Im[\Hbeta{1}]^{12}|}{\sqrt{\det(\Re\Hbeta{1})}}.
  \label{eq:complement-norm-from-endpoint}
\end{equation}
\end{proposition}

\begin{proof}
If $\dim_{\RR}\Tth^\perp=2$, choose a real SLD-orthonormal basis
$e'_1,e'_2$ of $\Tth^\perp$. In this basis, let $M'\in\RR^{2\times2}$
represent $\Pcal^\perp\circ\Drho\circ\Pcal^\perp$, with entries
$M'_{ij}:=\ips{e'_i}{(\Pcal^\perp\circ\Drho\circ\Pcal^\perp)(e'_j)}$.
Since $\Pcal^\perp\circ\Drho\circ\Pcal^\perp$ is skew-adjoint
with respect to the SLD inner product, $(M')^{\mathsf T}=-M'$, hence
$M'=M'_{12}\bigl(\begin{smallmatrix}0&1\\-1&0\end{smallmatrix}\bigr)$.
For $X\in\Tth^\perp$, write
$X=(e'_1,e'_2)\vct{x}=\sum_i x_i e'_i$ with $\vct{x}\in\RR^2$.
As in the proof of Lemma~\ref{lem:geometric-norm-relations},
SLD-orthonormality gives
\begin{equation}
  R^\perp=\sup_{\vct{x}\in\RR^2\setminus\{\vct{0}\}}
    \frac{\|M'\vct{x}\|_2}{\|\vct{x}\|_2}=|M'_{12}|,
  \qquad (M')^2=-(R^\perp)^2I_2.
  \label{eq:complement-matrix-norm}
\end{equation}
On $\Tth^\perp+\ii\Tth^\perp$, the inverse of
$\IdSuper+\ii\beta\Pcal^\perp\circ\Drho\circ\Pcal^\perp$ is represented by
$(I_2+\ii\beta M')^{-1}=(I_2-\ii\beta M')/(1-\beta^2(R^\perp)^2)$.
Define $B\in\RR^{2\times2}$ by
$B_j{}^a:=\ips{e'_j}{(\Pcal^\perp\circ\Drho)(\SLDdual{a})}$.
Then Eq.~\eqref{eq:complement-correction-Gram} gives
\begin{equation}
  \Hbeta{\beta}
  =B^{\mathsf T}(I_2+\ii\beta M')^{-1}B
  =\frac{B^{\mathsf T}B-\ii\beta B^{\mathsf T}M'B}
         {1-\beta^2(R^\perp)^2}.
  \label{eq:two-dimensional-complement-resolvent}
\end{equation}
At $\beta=0,1$, this gives $\Hbeta{0}=B^{\mathsf T}B$,
$\Re\Hbeta{1}=B^{\mathsf T}B/(1-(R^\perp)^2)$, and
$\Im\Hbeta{1}=-B^{\mathsf T}M'B/(1-(R^\perp)^2)$.
Substitution proves Eq.~\eqref{eq:four-dimensional-correction}.
By the identity following Eq.~\eqref{eq:tangent-compression-matrix},
$B^{\mathsf T}M'B=(\det B)M'$. Using $R^\perp=|M'_{12}|$ from
Eq.~\eqref{eq:complement-matrix-norm}, we obtain
\begin{subequations}\label{eq:complement-endpoint-determinants}
  \begin{align}
    \det(\Re\Hbeta{1})
    &=\frac{(\det B)^2}{(1-(R^\perp)^2)^2},
    \label{eq:complement-real-determinant}\\
    (\Im[\Hbeta{1}]^{12})^2
    &=\frac{(R^\perp)^2(\det B)^2}{(1-(R^\perp)^2)^2}.
    \label{eq:complement-imaginary-determinant}
  \end{align}
\end{subequations}
Eliminating $(\det B)^2$ gives
\begin{equation}
  (\Im[\Hbeta{1}]^{12})^2
  =(R^\perp)^2\det(\Re\Hbeta{1}).
  \label{eq:endpoint-correction-determinant}
\end{equation}
If $\Hbeta{0}>0$, then $\det B\ne0$, so
$\det(\Re\Hbeta{1})>0$ and Eq.~\eqref{eq:complement-norm-from-endpoint}
follows from Eq.~\eqref{eq:endpoint-correction-determinant}.

If $\dim_{\RR}\Tth^\perp\le1$,
skew-adjointness with respect to the SLD inner product gives
$\Pcal^\perp\circ\Drho\circ\Pcal^\perp=0$ and $R^\perp=0$.
By Eq.~\eqref{eq:complement-correction-Gram},
$\Hbeta{\beta}=\Hbeta{0}=\Hbeta{1}$ is real and has rank at most one.
Thus Eqs.~\eqref{eq:four-dimensional-correction} and
\eqref{eq:endpoint-correction-determinant} hold, and $\Hbeta{0}>0$
cannot occur.
\end{proof}

\begin{corollary}\label{cor:faithful-Gram-reconstruction}
Assume $\rhoth>0$ and $\dim_{\RR}\tTth\le4$. Then
\begin{equation}
  \Hbeta{\beta}
  =\frac{1-(R^\perp)^2}{1-\beta^2(R^\perp)^2}
    \bigl(\Re[\Zth-\tJth^{-1}]
      +\ii\beta\Im[\Zth-\tJth^{-1}]\bigr).
  \label{eq:faithful-correction-reconstruction}
\end{equation}
If $\tTth\ne\Tth$, then
\begin{equation}
  (R^\perp)^2
  =\frac{\tr\{\Jth(\Re\tZth+\Re\tJth^{-1}-2\Jth^{-1})\}}
         {\tr\{\Jth(\Re\tZth-\Re\tJth^{-1})\}}.
  \label{eq:faithful-complement-norm}
\end{equation}
The denominator is positive, including when $\Hbeta{0}$ has rank one.
If $\tTth=\Tth$, then $\Hbeta{\beta}=0$ and $R^\perp=0$.
\end{corollary}

\begin{proof}
Equation~\eqref{eq:faithful-correction-reconstruction} follows
from Eqs.~\eqref{eq:RLD-endpoint-correction} and \eqref{eq:four-dimensional-correction}
by direct substitution. Taking the real part of Eq.~\eqref{eq:four-dimensional-correction} gives
$\Re\Hbeta{\beta}=\Hbeta{0}/(1-\beta^2(R^\perp)^2)$. Hence
\begin{subequations}\label{eq:real-correction-endpoint}
  \begin{align}
    \Re\Hbeta{1}
    &=\frac{\Hbeta{0}}{1-(R^\perp)^2},
    \label{eq:real-endpoint-correction}\\
    \left.\frac{\mathrm{d}}{\mathrm{d}\beta}\Re\Hbeta{\beta}\right|_{\beta=1}
    &=\frac{2(R^\perp)^2}{(1-(R^\perp)^2)^2}\Hbeta{0}.
    \label{eq:real-endpoint-correction-derivative}
  \end{align}
\end{subequations}
These identities hold at arbitrary rank under $\dim_{\RR}\tTth\le4$,
as follows from Proposition~\ref{prop:four-dimensional-reconstruction}.
Taking real parts in Eq.~\eqref{eq:faithful-endpoint-Grams} and substituting
Eq.~\eqref{eq:real-correction-endpoint} gives
\begin{subequations}\label{eq:faithful-gram-differences}
  \begin{align}
    \Re\tJth^{-1}-\Jth^{-1}
    &=-\frac{1-(R^\perp)^2}{(1-(R^\perp)^2)^2}\Hbeta{0},
    \label{eq:RLD-real-gram-difference}\\
    \Re\tZth-\Jth^{-1}
    &=\frac{1+(R^\perp)^2}{(1-(R^\perp)^2)^2}\Hbeta{0}.
    \label{eq:SLD-real-gram-difference}
  \end{align}
\end{subequations}
Here $\Re\Zth=\Jth^{-1}$.
Taking the sum and difference, multiplying by $\Jth$,
and taking traces gives
\begin{subequations}\label{eq:faithful-weighted-combinations}
  \begin{align}
    \tr\{\Jth(\Re\tZth+\Re\tJth^{-1}-2\Jth^{-1})\}
    &=\frac{2(R^\perp)^2}{(1-(R^\perp)^2)^2}
      \tr\{\Jth\Hbeta{0}\},
    \label{eq:faithful-weighted-sum}\\
    \tr\{\Jth(\Re\tZth-\Re\tJth^{-1})\}
    &=\frac{2}{(1-(R^\perp)^2)^2}
      \tr\{\Jth\Hbeta{0}\}.
    \label{eq:faithful-weighted-difference}
  \end{align}
\end{subequations}
If $\tTth\ne\Tth$, then $0\ne\Hbeta{0}\ge0$, so
$\tr\{\Jth\Hbeta{0}\}>0$.
Taking the ratio of Eqs.~\eqref{eq:faithful-weighted-sum} and
\eqref{eq:faithful-weighted-difference} gives Eq.~\eqref{eq:faithful-complement-norm}.
\end{proof}
For full-rank states with $\dim_{\RR}\tTth\le4$,
Eq.~\eqref{eq:dual-curve-correction} therefore expresses
$\Lscr_{(1-\beta)/2}$ as a rational function of $\beta$ using only
the four Gram matrices $\Jth^{-1}$, $\tJth^{-1}$, $\Zth$, and $\tZth$.

\begin{proposition}\label{prop:weak-complement-reduction}
Suppose $\Pcal^\perp\circ\Drho\circ\Pcal^\perp=0$, equivalently
$R^\perp=0$. Then $\dim_{\RR}\tTth\le4$ and
\begin{subequations}\label{eq:weak-complement-reduction}
  \begin{align}
    \Hbeta{\beta}&=\Hbeta{0}=\Hbeta{1},\qquad |\beta|\le1,
    \label{eq:constant-complement-correction}\\
    \Lscr_{(1-\beta)/2}
    &=\CS[W]-2\beta\sqrt{\det W}\,\Im\Zth^{12}
      -\beta^2\tr\{W\Hbeta{1}\},
    \label{eq:quadratic-dual-curve}\\
    \CH[W]
    &=\begin{cases}
      \CZ[W]-\tr\{W\Hbeta{1}\},
        &\CZ[W]-\CS[W]\ge2\tr\{W\Hbeta{1}\},\\[3pt]
      \displaystyle\CS[W]
        +\frac{(\CZ[W]-\CS[W])^2}{4\tr\{W\Hbeta{1}\}},
        &\CZ[W]-\CS[W]<2\tr\{W\Hbeta{1}\}.
    \end{cases}
    \label{eq:weak-complement-Holevo}
  \end{align}
\end{subequations}
The denominator in the second case is strictly positive.
\end{proposition}

\begin{proof}
The space $\Tth+(\Pcal^\perp\circ\Drho)(\Tth)$ is $\Drho$-invariant and contains
$\Tth$. By minimality,
\begin{equation}
  \tTth=\Tth\oplus(\Pcal^\perp\circ\Drho)(\Tth).
  \label{eq:weak-complement-direct-sum}
\end{equation}
Since $\dim_{\RR}\Tth=2$, we have $\dim_{\RR}\tTth\le4$.
Under the assumption of the proposition,
Eq.~\eqref{eq:complement-correction-Gram} gives
$\Hbeta{\beta}=\Hbeta{0}=\Hbeta{1}$, which is real. Thus
Eq.~\eqref{eq:weighted-signed-contraction} gives
$\cv^\dagger\Hbeta{\beta}\cv=\tr\{W\Hbeta{1}\}$.
Substituting this identity into Eq.~\eqref{eq:dual-curve-correction}
proves Eq.~\eqref{eq:quadratic-dual-curve}.
For $0\le\beta\le1$,
\begin{equation}
  \max\{\Lscr_{(1-\beta)/2},\Lscr_{(1+\beta)/2}\}
  =\CS[W]+\beta(\CZ[W]-\CS[W])-\beta^2\tr\{W\Hbeta{1}\}.
  \label{eq:weak-complement-signed-maximum}
\end{equation}
By Eq.~\eqref{eq:weighted-scalar-duality}, maximizing the right-hand side of
Eq.~\eqref{eq:weak-complement-signed-maximum} over $0\le\beta\le1$ gives
$\CH[W]$. Let $\beta^\star$ denote a maximizer.
By Eq.~\eqref{eq:correction-zero-invariance}, the model is D-invariant if and
only if $\Hbeta{1}=0$. Since $\Hbeta{1}=\Hbeta{0}\ge0$ and $W>0$, this is
equivalent to $\tr\{W\Hbeta{1}\}=0$. In this case, since the slope
$\CZ[W]-\CS[W]$ is nonnegative, we may take $\beta^\star=1$,
giving $\CH[W]=\CZ[W]$.

Otherwise, $\tr\{W\Hbeta{1}\}>0$. Completing the square gives the unique
maximizer
\begin{equation}
  \beta^\star
  =\min\left\{1,\frac{\CZ[W]-\CS[W]}{2\tr\{W\Hbeta{1}\}}\right\}.
  \label{eq:weak-complement-maximizer}
\end{equation}
If $\CZ[W]-\CS[W]\ge2\tr\{W\Hbeta{1}\}$, then $\beta^\star=1$.
Otherwise, $\beta^\star\in[0,1)$. Substituting the corresponding values of
$\beta^\star$ into Eq.~\eqref{eq:weak-complement-signed-maximum} gives the first
and second cases of Eq.~\eqref{eq:weak-complement-Holevo}, respectively.
The first case also includes D-invariant models.
\end{proof}

As shown in the proof of Proposition~\ref{prop:four-dimensional-reconstruction},
we have the following.
\begin{corollary}\label{cor:three-dimensional-extension}
If $\dim_{\RR}\tTth\le3$, then
$\Pcal^\perp\circ\Drho\circ\Pcal^\perp=0$.
\end{corollary}

When $\dim_{\RR}\tTth=3$ and $\rhoth>0$,
$\Hbeta{1}$ is real by Corollary~\ref{cor:three-dimensional-extension},
so Eq.~\eqref{eq:RLD-endpoint-correction} gives
\begin{equation}
  \begin{aligned}
    \CR[W]
    &=h[\tJth^{-1}\mid W]=h[\Zth-\Hbeta{1}\mid W]\\
    &=\tr\{W(\Zth-\Hbeta{1})\}
      +2\sqrt{\det W}\,|\Im\Zth^{12}|\\
    &=\CZ[W]-\tr\{W\Hbeta{1}\}.
  \end{aligned}
  \label{eq:three-dimensional-RLD-cost}
\end{equation}
Substitution into Eq.~\eqref{eq:weak-complement-Holevo} yields
\begin{equation}
  \CH[W]
  =\begin{cases}
    \CR[W],
      &\CR[W]\ge\tfrac12(\CZ[W]+\CS[W]),\\[3pt]
    \displaystyle\CS[W]
      +\frac{(\CZ[W]-\CS[W])^2}{4(\CZ[W]-\CR[W])},
      &\CR[W]<\tfrac12(\CZ[W]+\CS[W]).
  \end{cases}
  \label{eq:three-dimensional-Holevo-bound}
\end{equation}
This recovers Yamagata's result \cite[Theorems~4.1 and~4.2]{Yamagata21}.
For D-invariant models with $\rhoth>0$, we also recover
$\CH[W]=\CZ[W]=\CR[W]$ \cite{AlbarelliTsangDatta20,Suzuki16,Yamagata21}.
The condition in Proposition~\ref{prop:weak-complement-reduction},
however, excludes pure-state models with $0<R<1$, as we show below.
To recover Matsumoto's result~\cite{Matsumoto02} for two-parameter pure-state
models, we consider a different simplification of
Eq.~\eqref{eq:four-dimensional-correction} under the assumption that
$\dim_{\RR}\tTth\le4$.

\begin{lemma}\label{lem:real-part-proportionality}
Assume $\dim_{\RR}\tTth\le4$ and
$\Re\Hbeta{1}=\kappa\Re\Zth$ for some $\kappa\ge0$. Then
\begin{subequations}\label{eq:real-part-proportionality}
  \begin{align}
    \kappa&=\frac{R_0^2-R^2}{1-(R^\perp)^2},
    \label{eq:real-proportionality-coefficient}\\
    \Hbeta{\beta}
    &=\frac{(R_0^2-R^2)\Re\Zth
       +\ii\beta(1-(R^\perp)^2)\Im\Hbeta{1}}
       {1-\beta^2(R^\perp)^2},\qquad |\beta|\le1.
    \label{eq:real-proportional-correction}
  \end{align}
\end{subequations}
\end{lemma}

\begin{proof}
Using the dual SLDs in Eq.~\eqref{eq:SLD-data}, write any $X\in\Tth$ as
$X=(\SLDdual{1},\SLDdual{2})\vct{x}=\sum_a x_a\SLDdual{a}$,
with $\vct{x}\in\RR^2$. Then
$\nrm{X}^2=\vct{x}^{\mathsf T}(\Re\Zth)\vct{x}$. Hence
\begin{equation}
  \begin{aligned}
    \nrm{(\Pcal^\perp\circ\Drho)(X)}^2
    &=\vct{x}^{\mathsf T}\Hbeta{0}\vct{x}\\
    &=(1-(R^\perp)^2)\vct{x}^{\mathsf T}(\Re\Hbeta{1})\vct{x}\\
    &=(1-(R^\perp)^2)\kappa\vct{x}^{\mathsf T}(\Re\Zth)\vct{x}\\
    &=(1-(R^\perp)^2)\kappa\nrm{X}^2,
  \end{aligned}
  \label{eq:real-proportional-complement-norm}
\end{equation}
where the second and third equalities follow from
Eq.~\eqref{eq:real-endpoint-correction} and the assumed proportionality,
respectively. The SLD-orthogonal decomposition in Eq.~\eqref{eq:tangent-action-decomposition}
then gives
\begin{equation}
  \nrm{\Drho(X)}^2
  =[R^2+(1-(R^\perp)^2)\kappa]\nrm{X}^2,
  \qquad X\in\Tth.
  \label{eq:real-proportional-tangent-norm}
\end{equation}
Dividing both sides by $\nrm{X}^2$ and taking the supremum over
$X\in\Tth\setminus\{0\}$ gives $R_0^2=R^2+(1-(R^\perp)^2)\kappa$,
which yields Eq.~\eqref{eq:real-proportionality-coefficient}.
With this value of $\kappa$, substituting $\Re\Hbeta{1}=\kappa\Re\Zth$
into Eq.~\eqref{eq:four-dimensional-correction} gives the second identity.
\end{proof}

As the amplitude-damping model in Example~\ref{ex:amplitude-damping}
shows, the condition $\Re\Hbeta{1}=\kappa\Re\Zth$ in
Lemma~\ref{lem:real-part-proportionality} is strictly weaker than the condition
$\Hbeta{1}=\kappa\Zth$. Under the latter condition, the objective function
$\max\{\Lscr_{(1-\beta)/2},\Lscr_{(1+\beta)/2}\}$ in
Eq.~\eqref{eq:full-proportional-Holevo} can be expressed using only the four
quantities $R_0$, $R$, $\CS[W]$, and $\CZ[W]$.

\begin{proposition}\label{prop:full-Gram-proportionality}
Assume $\dim_{\RR}\tTth\le4$ and $\Hbeta{1}=\kappa\Zth$ for some
$\kappa\ge0$. For $|\beta|<1$,
\begin{subequations}\label{eq:full-Gram-reduction}
  \begin{align}
    \Hbeta{\beta}
    &=\frac{R_0^2-R^2}{1-\beta^2R^2}
      (\Re\Zth+\ii\beta\Im\Zth),
    \label{eq:full-proportional-correction}\\
    \Lscr_{(1-\beta)/2}
    &=\frac{1-\beta^2R_0^2}{1-\beta^2R^2}
      [\CS[W]-2\beta\sqrt{\det W}\,\Im\Zth^{12}],
    \label{eq:full-proportional-dual-curve}\\
    \CH[W]
    &=\sup_{0\le\beta<1}
      \frac{1-\beta^2R_0^2}{1-\beta^2R^2}
      [\CS[W]+\beta(\CZ[W]-\CS[W])].
    \label{eq:full-proportional-Holevo}
  \end{align}
\end{subequations}
If $\Hbeta{1}\ne0$, then $R^\perp=R<1$ and the first two formulas
also hold at $\beta=\pm1$. If $\Hbeta{1}=0$, then
$\Hbeta{\beta}=0$ and $\CH[W]=\CZ[W]$.
\end{proposition}

\begin{proof}
If $\Hbeta{1}=0$, then $R_0=R$ and the model is D-invariant
by Eq.~\eqref{eq:correction-zero-invariance}. In this case, all the claims
follow from Proposition~\ref{prop:weak-complement-reduction}.

Suppose now that $\Hbeta{1}\ne0$.
By Lemma~\ref{lem:real-part-proportionality}, $\kappa$ is given by
Eq.~\eqref{eq:real-proportionality-coefficient}.
Then $\kappa>0$, and Eq.~\eqref{eq:real-endpoint-correction} gives
$\Hbeta{0}>0$. Thus Eq.~\eqref{eq:complement-norm-from-endpoint} yields
\begin{equation}
  1>R^\perp
  =\frac{|\Im[\Hbeta{1}]^{12}|}{\sqrt{\det(\Re\Hbeta{1})}}
  =\frac{\kappa|\Im\Zth^{12}|}{\sqrt{\det(\kappa\Re\Zth)}}=R,
  \label{eq:full-proportional-complement-norm}
\end{equation}
where we used the assumed proportionality and
Eq.~\eqref{eq:tangent-compression-Gram}. Substituting $R^\perp=R$ and
$\Im\Hbeta{1}=\kappa\Im\Zth$ into
Eq.~\eqref{eq:real-proportional-correction} gives
Eq.~\eqref{eq:full-proportional-correction}.
Applying Eq.~\eqref{eq:weighted-signed-contraction} to the Hermitian matrices
$\Re\Zth$ and $\ii\Im\Zth$ gives
$\cv^\dagger(\Re\Zth)\cv=\tr\{W\Re\Zth\}=\CS[W]$ and
$\cv^\dagger(\ii\Im\Zth)\cv=-2\sqrt{\det W}\,\Im\Zth^{12}$, respectively.
Substituting the expression for $\Hbeta{\beta}$ into
Eq.~\eqref{eq:dual-curve-correction} and using both identities yields
Eq.~\eqref{eq:full-proportional-dual-curve}.
With $u=(1-\beta)/2$, the last equality in Eq.~\eqref{eq:weighted-scalar-duality}
gives $\CH[W]=\sup_{|\beta|<1}\Lscr_{(1-\beta)/2}$.
Taking the larger of the two values in
Eq.~\eqref{eq:full-proportional-dual-curve} at $\beta$ and $-\beta$ then
gives Eq.~\eqref{eq:full-proportional-Holevo}.
\end{proof}

\begin{proposition}\label{prop:full-Gram-geometry}
The following conditions are equivalent:
\begin{enumerate}
  \item[(i)] $\dim_{\RR}\tTth\le4$ and
    $\Hbeta{1}=\kappa\Zth$ for some $\kappa\ge0$.
  \item[(ii)] $\Drho^2|_{\tTth}=-R_0^2\IdSuper$.
\end{enumerate}
\end{proposition}
The proof is given in Appendix~\ref{app:full-Gram-geometry}.

\begin{corollary}\label{cor:invariant-and-pure-reductions}
D-invariant and pure-state models satisfy condition (ii) of
Proposition~\ref{prop:full-Gram-geometry}, with $R_0=R$ and $R_0=1$,
respectively. Consequently, Eq.~\eqref{eq:full-Gram-reduction} holds.
\end{corollary}

\begin{proof}
For a D-invariant model, $\tTth=\Tth$ and
$R_0=\|\Drho\circ\Pcal\|_{\rhoth}
=\|\Pcal\circ\Drho\circ\Pcal\|_{\rhoth}=R$.
By Eq.~\eqref{eq:tangent-compression-square},
\begin{equation}
  \Drho^2\big|_{\tTth}
  =\Drho^2\big|_{\Tth}
  =(\Pcal\circ\Drho\circ\Pcal)^2\big|_{\Tth}
  =-R^2\IdSuper=-R_0^2\IdSuper.
  \label{eq:D-invariant-commutation-square}
\end{equation}

For a pure-state model, Eq.~\eqref{eq:beta-LD-operator} at $\beta=0$
gives $\Tr\{\rhoth\SLD{a}\}=0$, and hence
$\rhoth\SLD{a}\rhoth=0$. Since $\Pi_0=I-\rhoth$ and $\SLD{a}\in\Eth$,
Eq.~\eqref{eq:operator-space} gives
$(I-\rhoth)\SLD{a}(I-\rhoth)=0$, so
\begin{equation}
  \SLD{a}=(I-\rhoth)\SLD{a}\rhoth
    +\rhoth\SLD{a}(I-\rhoth).
  \label{eq:pure-SLD-decomposition}
\end{equation}
By Proposition~\ref{prop:commutation-equation} and $\rhoth^2=\rhoth$,
$\Drho(X)=\ii(X\rhoth-\rhoth X)$ for $X\in\Eth$. Therefore
\begin{equation}
  \Drho^2(\SLD{a})
  =-(\SLD{a}\rhoth-2\rhoth\SLD{a}\rhoth+\rhoth\SLD{a})
  =-\SLD{a}.
  \label{eq:pure-SLD-commutation-square}
\end{equation}
Thus $\Drho^2|_{\tTth}=-\IdSuper$ \cite{FujiwaraNagaoka99}, showing that
condition (ii) of Proposition~\ref{prop:full-Gram-geometry} holds with
$R_0=1$.
\end{proof}
For D-invariant models, substituting $R_0=R$ into
Eq.~\eqref{eq:full-proportional-Holevo} and using $\CZ[W]\ge\CS[W]$
recovers $\CH[W]=\CZ[W]$.
For pure-state models, $R_0=1$, and Eq.~\eqref{eq:full-proportional-Holevo}
becomes
\begin{equation}
  \CH[W]
  =\sup_{0\le\beta<1}
    \frac{1-\beta^2}{1-\beta^2R^2}
    [\CS[W]+\beta(\CZ[W]-\CS[W])].
  \label{eq:pure-state-Holevo-bound}
\end{equation}
In particular, for $W=\Jth$, we have $\CS[\Jth]=2$ and
\begin{equation}
  \CZ[\Jth]
  =\tr\{\Jth\Re\Zth\}
    +2\sqrt{\det\Jth}\,|\Im\Zth^{12}|
  =\CS[\Jth]+2R,
  \label{eq:SLD-weight-Z-bound}
\end{equation}
where we used Eq.~\eqref{eq:tangent-compression-Gram}.
Substituting Eq.~\eqref{eq:SLD-weight-Z-bound} into
Eq.~\eqref{eq:pure-state-Holevo-bound} gives
\begin{equation}
  \CH[\Jth]
  =\sup_{0\le\beta<1}\frac{2(1-\beta^2)}{1-\beta R}.
  \label{eq:pure-state-SLD-weight-maximization}
\end{equation}
For $0\le R<1$, differentiation gives the unique maximizer
$\beta^\star=R/(1+\sqrt{1-R^2})$. For $R=1$, the objective function
reduces to $2(1+\beta)$, whose supremum is $4$. Hence
\begin{equation}
  \CH[\Jth]=\frac{4}{1+\sqrt{1-R^2}},
  \label{eq:pure-state-SLD-weight-Holevo-bound}
\end{equation}
in agreement with Matsumoto's result~\cite[Eq.~(18)]{Matsumoto02}.

\begin{figure}[!htb]
  \centering
  % Two-parameter models at a fixed parameter value.
\begin{tikzpicture}[line join=round,line cap=round,font=\small,
                    inner sep=1pt,outer sep=0pt,
                    endpoint/.style={font=\footnotesize,inner xsep=2pt,inner ysep=1.5pt,
                                     rounded corners=1pt,fill=#1},
                    example/.style={draw=black!70,line width=.66pt},
                    condition/.style={rounded corners=9pt,line width=1.05pt}]
  \definecolor{clBlue}{HTML}{1959A6}
  \definecolor{clRed}{HTML}{C33436}
  \definecolor{clAC}{HTML}{007263}
  \definecolor{clD}{HTML}{6939A0}
  \def\bluearea{(-6.99,-2.20) rectangle (2.51,2.20)}
  \def\redarea{(-2.51,-2.13) rectangle (6.99,2.13)}
  \def\acarea{(-6.42,-3.62) rectangle (2.44,.34)}
  \def\darea{(-2.44,-.34) rectangle (2.44,2.06)}
  % Pure-state models have R_0=1 and avoid the band R_0=0.
  \def\purearea{(1.24,1.25) .. controls (2.53,1.51) and (3.69,.99) .. (5.29,.99)
    .. controls (7.29,.99) and (7.29,-.99) .. (5.29,-.99)
    .. controls (3.69,-.99) and (2.53,-1.51) .. (1.24,-1.25)
    .. controls (.56,-1.12) and (.67,-.56) .. (1.3,-.56)
    -- (2.52,-.56) .. controls (3.08,-.56) and (3.08,.56) .. (2.52,.56)
    -- (1.3,.56) .. controls (.67,.56) and (.56,1.12) .. cycle}

  \fill[condition,clBlue!10] \bluearea;
  \fill[condition,clRed!9] \redarea;
  \fill[clAC!11,rounded corners=8pt] \acarea;
  % Colour the entire overlap before separating coincident outlines.
  \begin{scope}
    \clip[rounded corners=9pt] \bluearea;
    \clip[rounded corners=9pt] \redarea;
    \fill[clAC!11] (-3,-3) rectangle (3,.34);
    \fill[clD!16] (-3,-.34) rectangle (3,3);
    \clip[rounded corners=6pt] \darea;
    \clip[rounded corners=8pt] \acarea;
    \foreach \x in {-3.3,-3.2,...,2.6} {
      \draw[clAC!36,line width=.38pt] (\x,-.35) -- ++(.7,.7);
    }
  \end{scope}

  % Mark just the two intersections with pure-state models.
  \begin{scope}
    \clip \purearea;
    \path[pattern={Dots[distance=3.6pt,radius=.49pt]},pattern color=clD!65,
          rounded corners=6pt] \darea;
    \path[pattern={Dots[distance=3.6pt,radius=.49pt]},pattern color=clAC!65,
          rounded corners=8pt] \acarea;
  \end{scope}

  \draw[black!85,line width=.8pt,rounded corners=4pt] (-7.39,-2.72) rectangle (7.39,3.10);
  \node at (0,2.73) {$\dim_{\RR}\tTth\le 4$};
  \draw[condition,clBlue] \bluearea;
  \draw[condition,clRed] \redarea;
  % The green dashes follow the right edge of the purple outline.
  \draw[clD,line width=1.03pt,rounded corners=6pt] \darea;
  \draw[clAC,dash pattern=on 4pt off 2.3pt,line width=.95pt,rounded corners=8pt]
    \acarea;
  \node[clBlue] at (-4.73,1.69) {$\Pcal^\perp\circ\Drho\circ\Pcal^\perp=0$};
  \node[clRed] at (4.74,1.63) {$\Drho^2|_{\tTth}=-R_0^2\IdSuper$};
  \draw[example] (-4.68,0) ellipse (1.38 and 1.06);
  \node at (-4.68,-.15) {$\dim_{\RR}\tTth=3$};
  \draw[example] \purearea;
  \node at (4.84,.27) {Pure states $(\Rightarrow R_0=1)$};
  \node at (4.84,-.27) {$0<R<1$};
  \node[endpoint=clD!16] at (1.51,.90) {$R=1$};
  \node[endpoint=clAC!11] at (1.51,-.90) {$R=0$};
  \node[clD] at (-.65,1.39) {D-invariant};
  \node[clD] at (-.65,.85) {$R=R_0$};
  \node[fill=clD!16,inner xsep=4pt,inner ysep=1.2pt,rounded corners=1pt] at (0,0) {$R=R_0=0$};
  \node[clAC] at (-2.03,-3.17) {Asymptotically classical\enspace $(R=0)$};
\end{tikzpicture}%
  \caption{
    Relations among classes of two-parameter models.
    The black rectangle represents the class considered in
    Proposition~\ref{prop:four-dimensional-reconstruction}.
    The blue and red regions correspond to the hypothesis of
    Proposition~\ref{prop:weak-complement-reduction} and condition~(ii) of
    Proposition~\ref{prop:full-Gram-geometry}, respectively.
    Their intersection is characterized by Eq.~\eqref{eq:model-class-intersection}.}
  \label{fig:model-classes}
\end{figure}
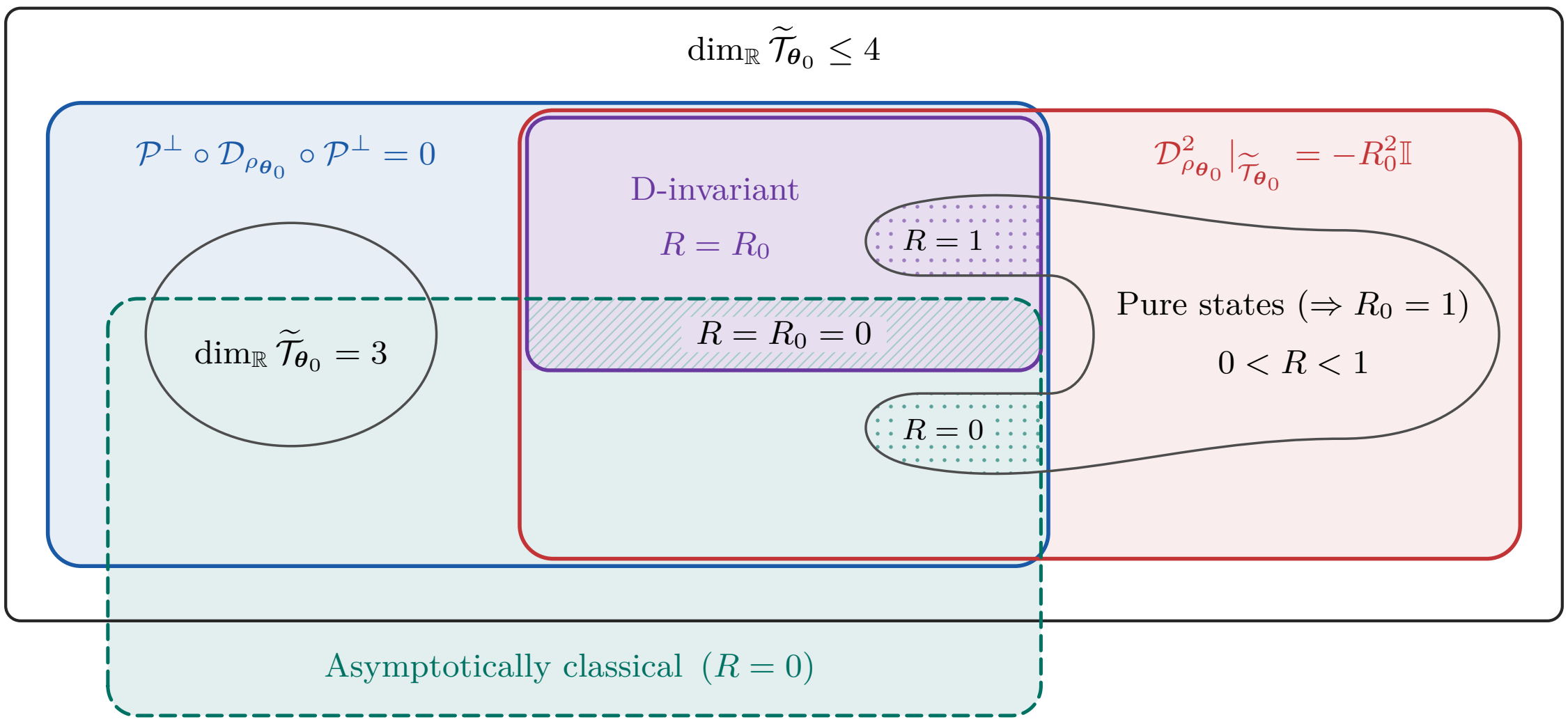

Figure~\ref{fig:model-classes} summarizes the relations among the classes of
two-parameter models considered in this section.
Proposition~\ref{prop:four-dimensional-reconstruction} expresses $\Hbeta{\beta}$
in terms of $\Hbeta{1}$ and $R^\perp$ when $\dim_{\RR}\tTth\le4$.
Each of the following two conditions implies $\dim_{\RR}\tTth\le4$ and further
simplifies the evaluation of the Holevo bound.
For models satisfying $\Pcal^\perp\circ\Drho\circ\Pcal^\perp=0$ (blue region),
Proposition~\ref{prop:weak-complement-reduction} gives the closed-form
expression in Eq.~\eqref{eq:weak-complement-Holevo}.
For models satisfying $\Drho^2|_{\tTth}=-R_0^2\IdSuper$ (red region),
Propositions~\ref{prop:full-Gram-proportionality} and~\ref{prop:full-Gram-geometry}
give the expression in Eq.~\eqref{eq:full-proportional-Holevo}.

By Corollary~\ref{cor:three-dimensional-extension}, the first condition holds
for D-invariant models and for all models with $\dim_{\RR}\tTth=3$.
By Corollary~\ref{cor:invariant-and-pure-reductions}, the second condition holds
for D-invariant and pure-state models.
Thus all D-invariant models satisfy both conditions, i.e., the purple region
in Figure~\ref{fig:model-classes} is contained in the intersection of the blue
and red regions.
The blue and red regions also overlap outside the purple region.
A model in the red region that is not D-invariant lies in the blue region
if and only if it is asymptotically classical.
Denoting each class by its defining condition in braces, we obtain
\begin{equation}
  \begin{aligned}
    &\{\Pcal^\perp\circ\Drho\circ\Pcal^\perp=0\}
      \cap\{\Drho^2|_{\tTth}=-R_0^2\IdSuper\}\\
    &\quad=\{\text{D-invariant}\}
      \cup\bigl(\{\text{asymptotically classical}\}
      \cap\{\Drho^2|_{\tTth}=-R_0^2\IdSuper\}\bigr).
  \end{aligned}
  \label{eq:model-class-intersection}
\end{equation}
To prove Eq.~\eqref{eq:model-class-intersection}, it suffices to establish the
following equivalences under the assumption that $\Drho^2|_{\tTth}=-R_0^2\IdSuper$.
\begin{equation}
  \begin{aligned}
    \Pcal^\perp\circ\Drho\circ\Pcal^\perp=0
    &\iff R^\perp=0\\
    &\iff R=0\ \text{or}\ R=R_0\\
    &\iff \text{the model is asymptotically classical or D-invariant}.
  \end{aligned}
  \label{eq:model-class-intersection-criterion}
\end{equation}
The first equivalence follows from Eq.~\eqref{eq:complement-compression-norm}
and the positive definiteness of the induced SLD norm in Eq.~\eqref{eq:induced-operator-norm}.
The last equivalence follows from two characterizations.
By Eq.~\eqref{eq:tangent-compression-Gram} and the argument following
Eq.~\eqref{eq:asymptotic-classicality}, $R=0$ if and only if the model is
asymptotically classical.
By Eq.~\eqref{eq:correction-zero-invariance}, $R=R_0$ if and only if the model
is D-invariant.
It remains to prove the second equivalence.
If $R=R_0$, then D-invariance gives $\Tth^\perp=\{0\}$, so $R^\perp=0$.
If $R\ne R_0$, then $\Hbeta{1}\ne0$ by Eq.~\eqref{eq:correction-zero-invariance}.
Under the assumption that $\Drho^2|_{\tTth}=-R_0^2\IdSuper$,
Proposition~\ref{prop:full-Gram-geometry} ensures that the hypotheses of
Proposition~\ref{prop:full-Gram-proportionality} hold.
Hence $R^\perp=R$, so in this case $R^\perp=0$ if and only if $R=0$.

A model is both D-invariant and asymptotically classical (hatched region)
if and only if $R=R_0=0$.
For pure-state models, $R_0=1$ by Corollary~\ref{cor:invariant-and-pure-reductions}.
Thus Eq.~\eqref{eq:model-class-intersection-criterion} shows that a pure-state model
satisfies $\Pcal^\perp\circ\Drho\circ\Pcal^\perp=0$ if and only if
$R=0$ or $R=1$ (dotted regions).
In Appendix~\ref{app:qutrit-model-classes}, we construct
five qutrit models to show that certain regions of Figure~\ref{fig:model-classes}
are nonempty.

\section{Applications}
\label{sec:applications}

In this section, we apply the results of
Section~\ref{sec:explicit-reductions} to the amplitude-damping model studied by
Conlon \textit{et~al.}~\cite[Sec.~3.2.2]{ConlonLamAssad23}.
We show how two choices of the input state lead to different simplifications
of the Holevo bound even though the SLD Fisher information matrix is the same
for both.

\begin{example}\label{ex:amplitude-damping}
We prepare the two-qubit state $|\psi\rangle:=a|01\rangle+b|10\rangle$
on $\Hcal=\CC^2\otimes\CC^2$, where $a,b>0$ are fixed and $a^2+b^2=1$.
We encode the unknown rotation angles $\thetab=(\theta_x,\theta_y)^{\mathsf T}$
by applying the unitary $U_{\thetab}:=e^{\ii\theta_y\sigma_y/2}e^{\ii\theta_x\sigma_x/2}$
to the first qubit, where $\sigma_x$ and $\sigma_y$ are the Pauli matrices.
The first qubit then undergoes amplitude damping with known probability
$0<p<1$, while the second qubit serves as a noiseless ancilla.
We write $q:=1-p$ and denote the amplitude-damping channel by
$\Ncal_p(X):=\sum_{j=0}^1 M_jXM_j^\dagger$, with Kraus operators
\begin{equation}
  M_0:=|0\rangle\langle0|+\sqrt q\,|1\rangle\langle1|,
  \qquad M_1:=\sqrt p\,|0\rangle\langle1|.
  \label{eq:damping-channel}
\end{equation}
The resulting statistical model is
\begin{equation}
  \Mcal:=\left\{
    \rho_{\thetab}=(\Ncal_p\otimes\IdSuper)
      \bigl((U_{\thetab}\otimes I)|\psi\rangle\langle\psi|
        (U_{\thetab}^\dagger\otimes I)\bigr);
    \ \thetab\in\Theta
  \right\},
  \label{eq:damping-model}
\end{equation}
where $\Theta\subset\RR^2$ is an open neighborhood of
$\thetab_0=(0,0)^{\mathsf T}$. We evaluate the Holevo bound
at $\thetab_0$ for an arbitrary weight matrix $W$.

The state
$\rhoth=pb^2|00\rangle\langle00|
+(a|01\rangle+b\sqrt q\,|10\rangle)(a\langle01|+b\sqrt q\,\langle10|)$
has rank two. Define four Hermitian operators on $\CC^2\otimes\CC^2$ by
\begin{equation}
  e'_x:=-\sigma_y\otimes\sigma_z,\qquad
  e'_y:=\sigma_x\otimes\sigma_z,\qquad
  f'_x:=I\otimes\sigma_y,\qquad
  f'_y:=-I\otimes\sigma_x.
  \label{eq:damping-Pauli-basis}
\end{equation}
For $\mu=x,y$, set $e_\mu:=e'_\mu-\Pi_0e'_\mu\Pi_0$ and
$f_\mu:=f'_\mu-\Pi_0f'_\mu\Pi_0$, so that $e_\mu,f_\mu\in\Eth^{\mathrm{sa}}$.
The operators $e_x,e_y,f_x,f_y$ form an SLD-orthonormal set.

Solving the SLD equations for the model in Eq.~\eqref{eq:damping-model} gives
\begin{equation}
  \SLD{x}=\sqrt q\,e_x,\qquad \SLD{y}=\sqrt q\,e_y.
  \label{eq:damping-SLD-operators}
\end{equation}
Hence $\Tth=\spn_{\RR}\{\SLD{x},\SLD{y}\}=\spn_{\RR}\{e_x,e_y\}$.
Applying Eq.~\eqref{eq:commutation-Sylvester} to $e_x,e_y,f_x,f_y$ gives
\begin{equation}
  \begin{pmatrix}
    \Drho(e_x)&\Drho(e_y)\\
    \Drho(f_x)&\Drho(f_y)
  \end{pmatrix}
  =
  \begin{pmatrix}
    1-2b^2q&2ab\sqrt q\\
    2ab\sqrt q&b^2-a^2
  \end{pmatrix}
  \begin{pmatrix}
    e_y&-e_x\\
    f_y&-f_x
  \end{pmatrix}.
  \label{eq:damping-commutation-action}
\end{equation}
Thus $\spn_{\RR}\{e_x,e_y,f_x,f_y\}$ is $\Drho$-invariant and contains $\Tth$.
Since the coefficient $2ab\sqrt q$ is nonzero, the first row of
Eq.~\eqref{eq:damping-commutation-action} gives $f_x,f_y\in\tTth$.
Hence $\tTth=\spn_{\RR}\{e_x,e_y,f_x,f_y\}$ and $\dim_{\RR}\tTth=4$
for every input state $|\psi\rangle$ of the form given above.

Using the SLD operators in Eq.~\eqref{eq:damping-SLD-operators} and the
action of $\Drho$ in Eq.~\eqref{eq:damping-commutation-action}, we obtain
\begin{subequations}\label{eq:damping-local-data}
  \begin{align}
    \Jth&=qI_2,
    \label{eq:damping-SLD-Fisher}\\
    Z_{\thetab_0}&=\frac1q
      \begin{pmatrix}
        1&-\ii(1-2b^2q)\\
        \ii(1-2b^2q)&1
      \end{pmatrix},
    \label{eq:damping-Z-Gram}\\
    H_{\thetab_0}^{(1)}&=
      \begin{pmatrix}
        1&\ii(b^2-a^2)\\
        -\ii(b^2-a^2)&1
      \end{pmatrix}.
    \label{eq:damping-endpoint-Gram}
  \end{align}
\end{subequations}
The quantities defined in Eq.~\eqref{eq:geometric-norm-parameters}
are given by
\begin{equation}
  R=|1-2b^2q|,\qquad R^\perp=|b^2-a^2|,\qquad
  R_0^2=R^2+4a^2b^2q.
  \label{eq:damping-geometric-invariants}
\end{equation}
Equations~\eqref{eq:damping-Z-Gram}
and~\eqref{eq:damping-endpoint-Gram} give
$\Re\Hbeta{1}=q\Re\Zth$ but $\Hbeta{1}\ne q\Zth$.
Thus the model satisfies the hypothesis of
Lemma~\ref{lem:real-part-proportionality} with $\kappa=q$ but does not
satisfy that of Proposition~\ref{prop:full-Gram-proportionality}.
Equation~\eqref{eq:real-proportional-correction} yields, for $|\beta|\le1$,
\begin{equation}
  H_{\thetab_0}^{(\beta)}
  =\frac{4a^2b^2}{1-\beta^2(b^2-a^2)^2}
    \begin{pmatrix}
      1&\ii\beta(b^2-a^2)\\
      -\ii\beta(b^2-a^2)&1
    \end{pmatrix}.
  \label{eq:damping-beta-Gram}
\end{equation}
Substituting into Eq.~\eqref{eq:dual-curve-correction} and applying
Eq.~\eqref{eq:weighted-signed-contraction} gives
\begin{equation}
  \begin{aligned}
    \Lscr_{(1-\beta)/2}
    &=\frac{\tr\{W\}+2\beta(1-2b^2q)\sqrt{\det W}}{q}\\
    &\quad-\frac{4a^2b^2\beta^2}
      {1-\beta^2(b^2-a^2)^2}
      [\tr\{W\}-2\beta(b^2-a^2)\sqrt{\det W}].
  \end{aligned}
  \label{eq:damping-dual-curve}
\end{equation}
For the objective function in Eq.~\eqref{eq:damping-dual-curve},
Proposition~\ref{prop:weighted-scalar-duality} gives
$\CH[W]=\max_{-1\le\beta\le1}\Lscr_{(1-\beta)/2}$.
Table~\ref{tab:damping-inputs} classifies the input states according to the
two conditions $R=0$ and $R^\perp=0$ (see Eq.~\eqref{eq:damping-geometric-invariants}).

\begin{table}[!htb]
  \centering
  \caption{Classification of input states for the amplitude-damping model in
    Eq.~\eqref{eq:damping-model}. A check mark ($\checkmark$) indicates that
    the condition holds at $\thetab_0=\vct{0}$ and a cross ($\times$) that it fails.}
  \label{tab:damping-inputs}
  \renewcommand{\arraystretch}{1.18}
  \begin{tabular}{@{}lcc@{}}
    \hline
    Input state & $R=0$ & $R^\perp=0$\\
    \hline
    Bell input ($a=b$) & $\times$ & $\checkmark$\\
    $b^2=1/(2q)$, $0<p<1/2$ & $\checkmark$ & $\times$\\
    All other inputs & $\times$ & $\times$\\
    \hline
  \end{tabular}
\end{table}

For the Bell input $a=b=1/\sqrt2$, we have $R^\perp=0$
even though $\dim_{\RR}\tTth=4$. In this case, $\Hbeta{\beta}=I_2$
for all $|\beta|\le1$. Thus $\Lscr_{(1-\beta)/2}$ is quadratic in $\beta$,
and Proposition~\ref{prop:weak-complement-reduction} gives the Holevo bound
in closed form for arbitrary $W$.
For $W=I_2$, Eq.~\eqref{eq:damping-dual-curve} becomes
$\Lscr_{(1-\beta)/2}=(2+2p\beta)/q-2\beta^2$,
whose maximizer is $\beta^\star=\min\{1,p/(2q)\}$. Thus
\begin{equation}
  C_{\thetab_0}^{\mathrm H}[I_2]
  =\begin{cases}
    \displaystyle\frac{(2-p)^2}{2(1-p)^2},&0<p\le\frac23,\\[5pt]
    \displaystyle\frac{4p}{1-p},&\frac23<p<1,
  \end{cases}
  \label{eq:damping-Bell-Holevo}
\end{equation}
recovering the result of Conlon \textit{et~al.}~\cite[Eq.~(61)]{ConlonLamAssad23}.

For $0<p<1/2$, the input state in
\cite[Eq.~(63)]{ConlonLamAssad23} has $b^2=1/(2q)$ and $a^2=(1-2p)/(2q)$.
The model is then asymptotically classical ($R=0$).
By the argument for Figure~\ref{fig:bounds-from-objective}(c), we have
\begin{equation}
  \CH[W]=\CZ[W]=\CS[W]=\frac{\tr\{W\}}{1-p},
  \label{eq:damping-SLD-attaining-input}
\end{equation}
where the last equality uses $\Jth^{-1}=q^{-1}I_2$ from
Eq.~\eqref{eq:damping-SLD-Fisher}.
For $W=I_2$, this recovers the result of Conlon \textit{et~al.}~\cite[Eq.~(62)]{ConlonLamAssad23}
for $0<p<1/2$.
\end{example}

\section{Conclusion and Outlook}
\label{sec:conclusion-and-outlook}

We investigated how the structure of a two-parameter model
simplifies the evaluation of the Holevo bound.
We extended the one-dimensional maximization formula of
Sidhu \textit{et~al.}~\cite{SidhuEtAl21} to states of arbitrary rank and arbitrary
positive definite weight matrices (Proposition~\ref{prop:weighted-scalar-duality}).
We then expressed $\Lscr_{(1-\beta)/2}$ in terms of the dual SLD operators
and Holevo's commutation operator (Proposition~\ref{prop:dual-curve-correction}).
This expression remains well defined at both endpoints $\beta=\pm1$
even for rank-deficient states. For D-invariant models, the objective is
affine in $\beta$ and its maximum is $\CZ[W]$. For all other models,
the objective is strictly concave.

The curve $\beta\mapsto\Lscr_{(1-\beta)/2}$ also provides a unified graphical
interpretation of several Cram\'er--Rao-type bounds (Figure~\ref{fig:bounds-from-objective}).
For $0\le\beta<1$, the upper envelope of $\Lscr_{(1-\beta)/2}$ and its
reflection $\Lscr_{(1+\beta)/2}$ equals $\Cbeta{\beta}[W]$
(Eq.~\eqref{eq:beta-cost-two-signs}). Taking the supremum over $0\le\beta<1$
gives $\CH[W]=\CMLD[W]$ for two-parameter models of arbitrary rank
(Theorem~\ref{thm:Holevo-MLD-equality}).

When $\dim_{\RR}\tTth\le4$, Proposition~\ref{prop:four-dimensional-reconstruction}
expresses $\Hbeta{\beta}$ in terms of $\Hbeta{1}$ and $R^\perp$.
If, in addition, $\rhoth>0$, the four Gram matrices
$\Jth^{-1}$, $\tJth^{-1}$, $\Zth$, and $\tZth$ suffice to evaluate
$\Lscr_{(1-\beta)/2}$ at any $\beta\in[-1,1]$
(Corollary~\ref{cor:faithful-Gram-reconstruction}).
At arbitrary rank, the condition $\Pcal^\perp\circ\Drho\circ\Pcal^\perp=0$
makes $\Hbeta{\beta}$ independent of $\beta$. The objective is then at most
quadratic in $\beta$, yielding a closed-form expression for the Holevo bound
(Proposition~\ref{prop:weak-complement-reduction}).
This condition holds whenever $\dim_{\RR}\tTth\le3$
(Corollary~\ref{cor:three-dimensional-extension}).
For $\rhoth>0$, we thus recover Suzuki's formula for mixed qubit
states~\cite{Suzuki16} and Yamagata's extension~\cite{Yamagata21}.
The condition also holds for the amplitude-damping model with a Bell input,
for which $\dim_{\RR}\tTth=4$ (Example~\ref{ex:amplitude-damping}).

A second class of models is characterized by
$\Drho^2|_{\tTth}=-R_0^2\IdSuper$ (Proposition~\ref{prop:full-Gram-geometry}).
In this class, the objective function in Eq.~\eqref{eq:full-proportional-Holevo}
can be expressed using only $R_0$, $R$, $\CS[W]$, and $\CZ[W]$
(Proposition~\ref{prop:full-Gram-proportionality}).
For pure-state models, $R_0=1$ (Corollary~\ref{cor:invariant-and-pure-reductions}),
so Eq.~\eqref{eq:full-proportional-Holevo} reduces to
Eq.~\eqref{eq:pure-state-Holevo-bound} for arbitrary $W$.
For $W=\Jth$, this recovers Matsumoto's formula~\cite{Matsumoto02}.
As Figure~\ref{fig:model-classes} illustrates, a model in this second class
satisfies $\Pcal^\perp\circ\Drho\circ\Pcal^\perp=0$ if and only if it is
D-invariant or asymptotically classical
(Eq.~\eqref{eq:model-class-intersection-criterion}).

\medskip
A natural direction for future work is to extend our results to
models with nuisance parameters
\cite{SuzukiNuisance20,SuzukiYangHayashi20,YangChiribellaHayashi19}.
In the model of Eq.~\eqref{eq:model} with $p>2$, suppose we wish to estimate
$\thetab_{\mathrm I}:=(\theta^1,\theta^2)^{\mathsf T}$ while
$\thetab_{\mathrm N}:=(\theta^3,\ldots,\theta^p)^{\mathsf T}$ is unknown.
Define
\begin{equation}
  \mathcal X_{\thetab_0;\mathrm I}:=
  \left\{\vec X\in\bigl(\Eth^{\mathrm{sa}}\bigr)^2\,\middle|\,
    \begin{aligned}
      \Tr\{\rhoth X^a\}&=0,\\
      \Tr\{(\partial_b\rhoth)X^a\}&=\delta_b^a
    \end{aligned}
    \quad (a=1,2,\ b=1,\ldots,p)
  \right\}.
  \label{eq:outlook-interest-feasible-set}
\end{equation}
For a real symmetric $2\times2$ weight matrix $W_{\mathrm I}>0$, we write the
Holevo bound \cite[Eq.~(78)]{SuzukiYangHayashi20} as
$C^{\mathrm H}_{\thetab_0;\mathrm I}[W_{\mathrm I}]
:=\inf_{\vec X\in\mathcal X_{\thetab_0;\mathrm I}}h[Z[\vec X]\mid W_{\mathrm I}]$.
For any estimator locally unbiased for $\thetab_{\mathrm I}$ at $\thetab_0$
\cite[Eq.~(73)]{SuzukiYangHayashi20}, the weighted MSE is bounded below by
$C^{\mathrm H}_{\thetab_0;\mathrm I}[W_{\mathrm I}]$
\cite[Eq.~(79)]{SuzukiYangHayashi20}.
The argument in \cite[Appendix~C.6]{SuzukiYangHayashi20} applies to states
of arbitrary rank.

The reduction in Proposition~\ref{prop:Holevo-invariant-reduction} extends to
models with nuisance parameters by replacing $\Tth$ and $\tTth$ with their
effective counterparts $\Tth^{\mathrm{eff}}$ and $\tTth^{\mathrm{eff}}$, defined below.
Let $\Ncal_{\thetab_0}:=\spn_{\RR}\{\SLD{3},\ldots,\SLD{p}\}$ and let
$\Pcal_{\Ncal_{\thetab_0}}$ denote the SLD-orthogonal projector onto $\Ncal_{\thetab_0}$.
The effective SLDs \cite[Eq.~(84)]{SuzukiYangHayashi20}
$L^{\mathrm{eff}}_{\thetab_0,a}:=(\IdSuper-\Pcal_{\Ncal_{\thetab_0}})(\SLD{a})$,
$a=1,2$, span $\Tth^{\mathrm{eff}}:=\Tth\ominus\Ncal_{\thetab_0}$,
the SLD-orthogonal complement of $\Ncal_{\thetab_0}$ in $\Tth$.
For $B\in\tTth\ominus\Ncal_{\thetab_0}$, define
\begin{subequations}\label{eq:outlook-effective-extension}
  \begin{align}
    \Drho^{\mathrm{eff}}(B)
    &:=(\IdSuper-\Pcal_{\Ncal_{\thetab_0}})(\Drho(B)),
    \label{eq:outlook-effective-commutation}\\
    \tTth^{\mathrm{eff}}
    &:=\spn_{\RR}\{(\Drho^{\mathrm{eff}})^m(L^{\mathrm{eff}}_{\thetab_0,a})
      :a=1,2,\ m\ge0\}.
    \label{eq:outlook-effective-invariant-space}
  \end{align}
\end{subequations}
Thus, $\tTth^{\mathrm{eff}}$ is the minimal $\Drho^{\mathrm{eff}}$-invariant
extension of $\Tth^{\mathrm{eff}}$.
For $X^1,X^2\in\tTth\ominus\Ncal_{\thetab_0}$, replacing $\Drho$ by
$\Drho^{\mathrm{eff}}$ in Eq.~\eqref{eq:Holevo-Gram-commutation} leaves
$Z[\vec X]$ unchanged.
Proceeding as in the proof of Proposition~\ref{prop:Holevo-invariant-reduction},
we may restrict each $X^a$ to $\tTth^{\mathrm{eff}}$ without changing the infimum.

By Eq.~\eqref{eq:dual-SLD-responses}, the first two dual SLDs of the full model
are SLD-orthogonal to $\Ncal_{\thetab_0}$, so
$\vec L_{\mathrm I}:=(\SLDdual{1},\SLDdual{2})^{\mathsf T}\in(\Tth^{\mathrm{eff}})^2$.
The constraints in Eq.~\eqref{eq:outlook-interest-feasible-set} then fix the
SLD-orthogonal projection of each $X^a$ onto $\Tth^{\mathrm{eff}}$ to be
$\SLDdual{a}$. Hence,
\begin{equation}
  C^{\mathrm H}_{\thetab_0;\mathrm I}[W_{\mathrm I}]
  =\inf_{\vec X_\perp\in(\tTth^{\mathrm{eff}}\ominus\Tth^{\mathrm{eff}})^2}
    h[Z[\vec L_{\mathrm I}+\vec X_\perp]\mid W_{\mathrm I}].
  \label{eq:outlook-reduced-Holevo}
\end{equation}

Applying the arguments of Propositions~\ref{prop:weighted-scalar-duality}
and~\ref{prop:dual-curve-correction} to Eq.~\eqref{eq:outlook-reduced-Holevo}
should yield a one-dimensional maximization with an explicit objective function.
When $\dim_{\RR}\tTth^{\mathrm{eff}}\le3$, we expect the objective to be
at most quadratic in $\beta$, yielding a closed form for the bound
(cf.~Proposition~\ref{prop:weak-complement-reduction} and
Corollary~\ref{cor:three-dimensional-extension}).
When $\thetab_{\mathrm N}$ is known, Section~\ref{sec:dual-optimization} applies directly.
Suzuki, Yang, and Hayashi~\cite[Eq.~(80) and Sec.~7]{SuzukiYangHayashi20}
ask when the information loss, defined as the difference between the Holevo
bounds for unknown and known $\thetab_{\mathrm N}$, vanishes.
Comparing explicit expressions for the two bounds could yield nontrivial
sufficient conditions for zero information loss.

\section*{Note added}

While preparing this manuscript, we became aware of two recent
preprints by Yamagata~\cite{Yamagata26} and Niu \textit{et~al.}~\cite{NiuEtAl26}.
Yamagata~\cite[Corollary~2.10]{Yamagata26} proved that the Holevo and MLD
bounds coincide for two-parameter models of arbitrary rank, a result we
obtained independently in Theorem~\ref{thm:Holevo-MLD-equality}.
The function $g_W(t)$ introduced in
\cite[Sec.~7.3]{Yamagata26} coincides with our objective function
$\Lscr_{(1-t)/2}$ in Proposition~\ref{prop:weighted-scalar-duality}.
The relation between this function and the $\beta$-LD bound in
Eq.~\eqref{eq:beta-cost-two-signs}, as well as its connection with the work
of Sidhu \textit{et~al.}~\cite{SidhuEtAl21}, is also discussed in
\cite[Sec.~7.3]{Yamagata26}.

For two parameters, the general formula of
Niu \textit{et~al.}~\cite[Theorem~1, Eq.~(5)]{NiuEtAl26} reduces to the
one-dimensional maximization in Proposition~\ref{prop:weighted-scalar-duality}.
Writing their real skew-symmetric matrix as
$Y=\beta\bigl(\begin{smallmatrix}0&1\\-1&0\end{smallmatrix}\bigr)$
with $|\beta|\le1$, we obtain $C_Y[W]=\Lscr_{(1-\beta)/2}$.
For pure-state models and arbitrary $W>0$, their normalized objective
$f_t$ satisfies
$\CS[W]f_t(-\beta)=\Lscr_{(1-\beta)/2}$ for $|\beta|<1$,
where the right-hand side is given by
Eq.~\eqref{eq:full-proportional-dual-curve} with $R_0=1$.

In the present work, we express the objective function in terms of the dual
SLD operators and Holevo's commutation operator
(Proposition~\ref{prop:dual-curve-correction}).
This expression remains well defined at both endpoints $\beta=\pm1$
even for rank-deficient states.
Using Eq.~\eqref{eq:dual-curve-correction}, we show that the objective function
is affine in $\beta$ for D-invariant models and strictly concave otherwise.
Under the assumptions of Corollary~\ref{cor:faithful-Gram-reconstruction},
the four Gram matrices formed from the dual SLD and RLD operators suffice
to evaluate $\Lscr_{(1-\beta)/2}$ at any $\beta\in[-1,1]$.
For models satisfying $\Pcal^\perp\circ\Drho\circ\Pcal^\perp=0$,
we derive a closed-form expression for the Holevo bound
(Proposition~\ref{prop:weak-complement-reduction}).
We also characterize a second class of models
(Proposition~\ref{prop:full-Gram-geometry}) and determine the intersection
of the two classes (Eq.~\eqref{eq:model-class-intersection}).

\section*{Author contributions}

The author formulated the research questions, led the mathematical
analysis, and determined the content and structure of the manuscript.
ChatGPT, Codex, Claude, and Claude Code were used to explore ideas,
identify relevant literature, develop and check mathematical arguments,
generate code to check calculations and produce figures, and draft and
revise the manuscript. The author takes full responsibility for the entire
manuscript, including all results and derivations.

\section*{Acknowledgments}

The author acknowledges stimulating discussions with Shunsuke~Furukawa,
Kento~Tsubouchi, Kaito~Wada, and Nobuyuki~Yoshioka.
The author was supported by JST SPRING, Grant \mbox{Number~JPMJSP2123}, through
Keio-SPRING.

\printbibliography

\appendix
\section{Proof of Proposition~\ref{prop:weighted-scalar-duality}}
\label{app:scalar-supremum}

\begin{proof}
Let $Y_0$ be as in Eq.~\eqref{eq:weighted-encoding}.
For $Y_\perp\in\Tth^\perp+\ii\Tth^\perp$ and $u\in[0,1]$, define
\begin{equation}
  \begin{split}
    \Phi(Y_\perp,u)
    &:=\ipb{1-2u}{Y_0+Y_\perp}{Y_0+Y_\perp}\\
    &=u\bigl\|(Y_0+Y_\perp)\sqrt{\rhoth}\bigr\|_{\mathrm{HS}}^2
      +(1-u)\bigl\|\sqrt{\rhoth}(Y_0+Y_\perp)\bigr\|_{\mathrm{HS}}^2 ,
  \end{split}
  \label{eq:scalar-trace-objective}
\end{equation}
where $\lVert\cdot\rVert_{\mathrm{HS}}$ is the Hilbert--Schmidt norm. Then
\begin{equation}
  \CH[W]=\inf_{Y_\perp}\max_{0\le u\le1}\Phi(Y_\perp,u)
        =\sup_{0\le u\le1}\inf_{Y_\perp}\Phi(Y_\perp,u)
        =\sup_{0\le u\le1}\Lscr_u .
  \label{eq:Holevo-minimax}
\end{equation}
For the first equality, substitute the change of variables in
Eq.~\eqref{eq:weighted-encoding} into Eq.~\eqref{eq:Holevo-invariant-reduction}
and use $h[Z[\vec X]\mid W]=\max_{0\le u\le1}\Phi(Y_\perp,u)$ from
Eq.~\eqref{eq:quadratic-beta-form}.
For the second equality, $[0,1]$ is compact and convex, and the vector space
$\Tth^\perp+\ii\Tth^\perp$ is convex. For fixed $Y_\perp$, the map
$u\mapsto\Phi(Y_\perp,u)$ is continuous and affine. For fixed $u\in[0,1]$,
the map $Y_\perp\mapsto\Phi(Y_\perp,u)$ is continuous and convex, since
Eq.~\eqref{eq:scalar-trace-objective} is a nonnegative weighted sum of squared
norms of affine functions of $Y_\perp$. Sion's minimax theorem
\cite[p.~174]{Sion58} therefore gives the second equality.
The last equality is the definition of $\Lscr_u$ in Eq.~\eqref{eq:dual-constrained-quadratic}.

To prove the remaining equalities, we first show that $u\mapsto\Lscr_u$
is (i) nonnegative and bounded above, (ii) concave, and (iii) upper semicontinuous.

\emph{(i) Bounds.} Equation~\eqref{eq:scalar-trace-objective} gives
$\Phi(Y_\perp,u)\ge0$, so $\Lscr_u\ge0$. Taking $Y_\perp=0$ gives
\begin{equation}
  \begin{split}
    \Lscr_u &\le \Phi(0,u)=(1-u)\Phi(0,0)+u\Phi(0,1)\\
            &\le \max\{\Phi(0,0),\Phi(0,1)\}.
  \end{split}
  \label{eq:scalar-uniform-bound}
\end{equation}
The right-hand side is finite and independent of $u$.

\emph{(ii) Concavity.} For $u,u',t\in[0,1]$ and each $Y_\perp\in\Tth^\perp+\ii\Tth^\perp$,
\begin{equation}
  \Phi(Y_\perp,(1-t)u+tu')=(1-t)\Phi(Y_\perp,u)+t\Phi(Y_\perp,u')
  \ge(1-t)\Lscr_u+t\Lscr_{u'}.
  \label{eq:scalar-affine-concavity}
\end{equation}
Taking the infimum over $Y_\perp$ on the left gives
$\Lscr_{(1-t)u+tu'}\ge(1-t)\Lscr_u+t\Lscr_{u'}$.

\emph{(iii) Upper semicontinuity.} Let $u_n\to u$ in $[0,1]$. For each fixed
$Y_\perp\in\Tth^\perp+\ii\Tth^\perp$, the inequality $\Lscr_{u_n}\le\Phi(Y_\perp,u_n)$
and continuity in the second argument give
\begin{equation}
  \limsup_{n\to\infty}\Lscr_{u_n}
  \le\lim_{n\to\infty}\Phi(Y_\perp,u_n)=\Phi(Y_\perp,u).
  \label{eq:scalar-limsup-fixed-operator}
\end{equation}
Taking the infimum over $Y_\perp$ on the right gives
$\limsup_{n\to\infty}\Lscr_{u_n}\le\Lscr_u$.

We now show that $\sup_{0\le u\le1}\Lscr_u=\max_{0\le u\le1}\Lscr_u$.
By (i), the supremum in Eq.~\eqref{eq:Holevo-minimax} is finite.
By the definition of the supremum, for each $n\ge1$ choose $u_n\in[0,1]$
such that $\CH[W]-1/n<\Lscr_{u_n}\le\CH[W]$. Then $\Lscr_{u_n}\to\CH[W]$.
The sequence $(u_n)$ is bounded, so the Bolzano--Weierstrass theorem gives a
convergent subsequence $(u_{n_k})$. Its limit $u^\star$ lies in the closed
interval $[0,1]$. Applying (iii) along this subsequence gives
\begin{equation}
  \CH[W]=\limsup_{k\to\infty}\Lscr_{u_{n_k}}
  \le\Lscr_{u^\star}\le\sup_{0\le u\le1}\Lscr_u=\CH[W].
  \label{eq:scalar-supremum-attainment}
\end{equation}
Thus $\Lscr_{u^\star}=\CH[W]$.

Finally, we show that $\max_{0\le u\le1}\Lscr_u=\sup_{0<u<1}\Lscr_u$.
For $0<\varepsilon<1$, put $u_\varepsilon=(1-\varepsilon)u^\star+\varepsilon/2
\in(0,1)$. By (ii) and the nonnegativity of $\Lscr_{1/2}$ in (i),
\begin{equation}
  \CH[W]\ge\sup_{0<u<1}\Lscr_u\ge\Lscr_{u_\varepsilon}
  \ge(1-\varepsilon)\Lscr_{u^\star}+\varepsilon\Lscr_{1/2}
  \ge(1-\varepsilon)\CH[W].
  \label{eq:scalar-open-supremum}
\end{equation}
Letting $\varepsilon\downarrow0$ proves the last equality in
Eq.~\eqref{eq:weighted-scalar-duality}.
\end{proof}

\section{\texorpdfstring{Properties of the operator space $\Eth$}{Properties of the operator space L at theta0}}
\label{app:LD-superoperators}

Recall that $\Pi_0$ is the orthogonal projector onto $\ker\rhoth$.
Since $\rhoth N=0$ is equivalent to $\Pi_0N=N$, and $N\rhoth=0$ to $N\Pi_0=N$,
\begin{equation}
  \ker\Lrho\cap\ker\Rrho=\Pi_0\Bcal(\Hcal)\Pi_0
  :=\{\Pi_0 A\Pi_0:A\in\Bcal(\Hcal)\}.
  \label{eq:quotient-common-kernel}
\end{equation}
Thus Eq.~\eqref{eq:operator-equivalence} gives
\begin{equation}
  [A]=[A']\quad\Longleftrightarrow\quad A-A'=\Pi_0(A-A')\Pi_0.
  \label{eq:quotient-representative-criterion}
\end{equation}
In particular, $A-\Pi_0A\Pi_0=A'-\Pi_0A'\Pi_0$ whenever $[A]=[A']$.
The map in Eq.~\eqref{eq:quotient-operator-isomorphism} is therefore well defined.
It is complex-linear and has inverse $X\mapsto[X]$ for $X\in\Eth$.

For $v\in\ker\rhoth$, the nonnegative function $\thetab\mapsto\langle v|\rho_{\thetab}|v\rangle$
vanishes at the interior point $\thetab_0$. Hence $\langle v|\partial_a\rhoth|v\rangle=0$.
The polarization identity gives $\langle v|\partial_a\rhoth|w\rangle=0$ for all
$v,w\in\ker\rhoth$, so
\begin{equation}
  \Pi_0(\partial_a\rhoth)\Pi_0=0,\qquad a=1,\ldots,p.
  \label{eq:state-derivative-kernel}
\end{equation}
See also \cite[Eqs.~(A.64)--(A.68)]{YamaguchiTajimaQGT26}.
For $A,B\in\Bcal(\Hcal)$, set $A':=A-\Pi_0A\Pi_0$ and $B':=B-\Pi_0B\Pi_0$.
By Eq.~\eqref{eq:state-derivative-kernel} and $\rhoth\Pi_0=\Pi_0\rhoth=0$,
\begin{equation}
  \begin{aligned}
    \Tr\{\rhoth A'\}&=\Tr\{\rhoth A\},&
    \Tr\{(\partial_a\rhoth)A'\}&=\Tr\{(\partial_a\rhoth)A\},\\
    A'\rhoth B'&=A\rhoth B.
  \end{aligned}
  \label{eq:Holevo-restriction-identities}
\end{equation}
Applying these identities to $X^1,\ldots,X^p$ preserves the Holevo constraints and the
Gram matrix $Z[\vec X]$. Thus restricting the Hermitian variables to
$\Eth^{\mathrm{sa}}$ preserves the Holevo bound
\cite[Supplemental Material, Eqs.~(S7)--(S9)]{AlbarelliFrielDatta19}.

\section{Properties of the commutation operator}
\label{app:commutation-properties}

\begin{proposition}\label{prop:commutation-equation}
For $A\in\Eth$, $C=\Drho(A)$ is the unique solution in $\Eth$ of
\begin{equation}
  \rhoth C+C\rhoth=\ii(A\rhoth-\rhoth A).
  \label{eq:commutation-Sylvester}
\end{equation}
The identities in Eq.~\eqref{eq:commutation-beta-form} hold for all
$A,B\in\Eth$ and $|\beta|\le1$.
\end{proposition}
\begin{proof}
Applying $\Lrho+\Rrho$ to $C=\Drho(A)$ in Eq.~\eqref{eq:commutation-operator}
gives Eq.~\eqref{eq:commutation-Sylvester}. Uniqueness follows from the invertibility of
$\Lrho+\Rrho=2\Jbeta{0}$ on $\Eth$.

Equation~\eqref{eq:commutation-operator} gives
\begin{equation}
  \begin{aligned}
    \Jbeta{0}\circ(\IdSuper+\ii\beta\Drho)
    &=\frac12(\Lrho+\Rrho)+\frac{\beta}{2}(\Lrho-\Rrho)\\
    &=\frac{1+\beta}{2}\Lrho+\frac{1-\beta}{2}\Rrho
      =\Jbeta{\beta}.
  \end{aligned}
  \label{eq:commutation-factorization-proof}
\end{equation}
Applying both sides to $B$ and then using Eq.~\eqref{eq:beta-form}
gives Eq.~\eqref{eq:commutation-beta-inner-product}.
\end{proof}

\begin{proposition}\label{prop:commutation-SLD-properties}
For $A,B\in\Eth$, $\Drho$ has the following properties.
\begin{enumerate}
  \item[(i)] \emph{Preservation of adjoints}\quad
    $\Drho(A^\dagger)=\Drho(A)^\dagger$.
  \item[(ii)] \emph{Skew-adjointness with respect to the SLD inner product}\enspace
    $\ips{A}{\Drho(B)}=-\ips{\Drho(A)}{B}$.
  \item[(iii)] \emph{Contractivity in the SLD norm}\quad
    $\nrm{\Drho(A)}\le\nrm{A}$.
\end{enumerate}
\end{proposition}
\begin{proof}
\emph{(i).} Taking adjoints in Eq.~\eqref{eq:commutation-Sylvester} shows that
$\Drho(A)^\dagger\in\Eth$ solves the same equation with $A$ replaced by
$A^\dagger$. Uniqueness gives $\Drho(A^\dagger)=\Drho(A)^\dagger$.

\emph{(ii).} Equation~\eqref{eq:commutation-beta-inner-product} at $\beta=1$ gives
\begin{equation}
  \ips{A}{\ii\Drho(B)}=\ipr{A}{B}-\ips{A}{B}.
  \label{eq:commutation-skew-adjointness}
\end{equation}
Both the RLD and SLD forms on the right-hand side are Hermitian.
Hence $\ii\Drho$ is self-adjoint
with respect to the SLD inner product, which proves (ii).

\emph{(iii).} Let $\ii\Drho(A)=\lambda A$ for some nonzero $A\in\Eth$.
By Eq.~\eqref{eq:commutation-beta-inner-product} at $\beta=\pm1$,
\begin{equation}
  0\le\ipb{\pm1}{A}{A}=(1\pm\lambda)\nrm{A}^2.
  \label{eq:commutation-eigenvalue-bounds}
\end{equation}
Thus $-1\le\lambda\le1$. The spectral theorem for $\ii\Drho$ in the SLD
inner product now gives $\nrm{\Drho(B)}\le\nrm{B}$ for every $B\in\Eth$.
\end{proof}

\begin{proposition}\label{prop:commutator-trace}
For $A,B\in\Eth^{\mathrm{sa}}$, Eq.~\eqref{eq:commutation-commutator} holds.
\end{proposition}
\begin{proof}
For $A,B\in\Eth^{\mathrm{sa}}$, set $C:=\Drho(A)$. By
Proposition~\ref{prop:commutation-SLD-properties}(i), $C=C^\dagger$.
Equation~\eqref{eq:commutation-Sylvester} gives
\begin{equation}
  \ips{C}{B}
  =\tfrac12\Tr\{(\rhoth C+C\rhoth)B\}
  =\tfrac{\ii}{2}\Tr\{(A\rhoth-\rhoth A)B\}
  =\frac{\Tr\{\rhoth[A,B]\}}{2\ii}. \qedhere
  \label{eq:commutator-trace}
\end{equation}
\end{proof}

\section{Proof of Proposition~\ref{prop:full-Gram-geometry}}
\label{app:full-Gram-geometry}

\begin{proof}
Under (ii), $\Drho^2(\Tth)\subseteq\Tth$, so
$\Tth+\Drho(\Tth)$ is $\Drho$-invariant and contains $\Tth$.
Minimality gives $\tTth=\Tth+\Drho(\Tth)
=\Tth\oplus(\Pcal^\perp\circ\Drho)(\Tth)$.
Thus $\dim_{\RR}\tTth\le4$ under either condition.
If $R_0=R$, then $\tTth=\Tth$ and both conditions hold by
Eqs.~\eqref{eq:correction-zero-invariance} and
\eqref{eq:tangent-compression-square}, with $\kappa=0$ in (i).

Suppose $R_0>R$. We first show that either (i) or (ii) implies
\begin{equation}
  \ips{(\Pcal^\perp\circ\Drho)(X)}{(\Pcal^\perp\circ\Drho)(Y)}
  =(R_0^2-R^2)\ips{X}{Y},\qquad X,Y\in\Tth.
  \label{eq:appendix-isotropic-coupling}
\end{equation}

\emph{(i) $\Rightarrow$ \eqref{eq:appendix-isotropic-coupling}.}
By Eqs.~\eqref{eq:real-proportional-complement-norm} and
\eqref{eq:real-proportionality-coefficient},
$\nrm{(\Pcal^\perp\circ\Drho)(X)}^2
=(R_0^2-R^2)\nrm{X}^2$ for every $X\in\Tth$.
The polarization identity for the SLD inner product gives
Eq.~\eqref{eq:appendix-isotropic-coupling}.

\emph{(ii) $\Rightarrow$ \eqref{eq:appendix-isotropic-coupling}.}
Since $\Drho$ is skew-adjoint with respect to the SLD inner product,
we have, for $X,Y\in\Tth$,
\begin{subequations}\label{eq:appendix-tangent-inner-products}
  \begin{align}
    \ips{\Drho(X)}{\Drho(Y)}
    &=-\ips{X}{\Drho^2(Y)}=R_0^2\ips{X}{Y},
    \label{eq:appendix-full-action-inner-product}\\
    \ips{(\Pcal\circ\Drho)(X)}{(\Pcal\circ\Drho)(Y)}
    &=-\ips{X}{(\Pcal\circ\Drho\circ\Pcal)^2(Y)}
      =R^2\ips{X}{Y}.
    \label{eq:appendix-tangent-action-inner-product}
  \end{align}
\end{subequations}
The second equalities follow from (ii) and
Eq.~\eqref{eq:tangent-compression-square}, respectively.
Subtracting these identities using SLD-orthogonal decomposition proves
Eq.~\eqref{eq:appendix-isotropic-coupling}.

Define $(e_1,e_2):=(\SLDdual{1},\SLDdual{2})\Jth^{1/2}$,
an SLD-orthonormal basis of $\Tth$, and set
\begin{equation}
  e'_i:=\frac{(\Pcal^\perp\circ\Drho)(e_i)}{\sqrt{R_0^2-R^2}},
  \qquad i=1,2.
  \label{eq:appendix-coupled-basis}
\end{equation}
By Eq.~\eqref{eq:appendix-isotropic-coupling}, $e'_1,e'_2$ are
SLD-orthonormal. Since $\dim_{\RR}\Tth^\perp\le2$,
they form a basis of $\Tth^\perp$.
Let $M,M'\in\RR^{2\times2}$ represent
$\Pcal\circ\Drho\circ\Pcal$ and
$\Pcal^\perp\circ\Drho\circ\Pcal^\perp$ in these bases, with
$M_{ij}:=\ips{e_i}{\Drho(e_j)}$ and
$M'_{ij}:=\ips{e'_i}{\Drho(e'_j)}$.
Both are real skew-symmetric, and
Eqs.~\eqref{eq:tangent-matrix-norm} and \eqref{eq:complement-matrix-norm}
give $M^2=-R^2I_2$ and $(M')^2=-(R^\perp)^2I_2$.
The off-diagonal block satisfies
\begin{equation}
  \begin{aligned}
    \ips{e'_i}{\Drho(e_j)}
    &=\ips{e'_i}{(\Pcal^\perp\circ\Drho)(e_j)}\\
    &=\sqrt{R_0^2-R^2}\,\ips{e'_i}{e'_j}
      =\sqrt{R_0^2-R^2}\,\delta_{ij}.
  \end{aligned}
  \label{eq:appendix-off-diagonal-block}
\end{equation}
The other block follows from the skew-adjointness of
$\Drho$ with respect to the SLD inner product. In the basis $(e_1,e_2,e'_1,e'_2)$,
\begin{align}
  [\Drho]
  &=\begin{pmatrix}
      M&-\sqrt{R_0^2-R^2}\,I_2\\
      \sqrt{R_0^2-R^2}\,I_2&M'
    \end{pmatrix},
  \label{eq:appendix-commutation-blocks}\\
  [\Drho]^2
  &=\begin{pmatrix}
      -R_0^2I_2&-\sqrt{R_0^2-R^2}(M+M')\\
      \sqrt{R_0^2-R^2}(M+M')&-[R_0^2-R^2+(R^\perp)^2]I_2
    \end{pmatrix}.
  \label{eq:appendix-squared-commutation-blocks}
\end{align}
Under these common conditions, we show that (i) and (ii) are each
equivalent to $M'=-M$.

\emph{(i) $\Longleftrightarrow$ $M'=-M$.}
By the definition of $(e_1,e_2)$,
$[\ipr{e_i}{e_j}]
=\Jth^{1/2}[\ipr{\SLDdual{a}}{\SLDdual{b}}]\Jth^{1/2}
=\Jth^{1/2}\Zth\Jth^{1/2}$.
Equation~\eqref{eq:commutation-beta-inner-product} at $\beta=1$ and
SLD-orthonormality give
\begin{equation}
  \Jth^{1/2}\Zth\Jth^{1/2}=I_2+\ii M.
  \label{eq:appendix-normalized-Z-Gram}
\end{equation}
Equation~\eqref{eq:two-dimensional-complement-resolvent} at $\beta=1$ gives
\begin{equation}
  \begin{aligned}
    \Jth^{1/2}\Hbeta{1}\Jth^{1/2}
    &=\frac{(B\Jth^{1/2})^{\mathsf T}(I_2-\ii M')
        (B\Jth^{1/2})}{1-(R^\perp)^2}\\
    &=\frac{R_0^2-R^2}{1-(R^\perp)^2}(I_2-\ii M'),
  \end{aligned}
  \label{eq:appendix-normalized-correction-Gram}
\end{equation}
where $B\Jth^{1/2}
=[\ips{e'_i}{(\Pcal^\perp\circ\Drho)(e_j)}]
=\sqrt{R_0^2-R^2}\,I_2$ by Eq.~\eqref{eq:appendix-off-diagonal-block}.
If $M'=-M$, comparison of Eqs.~\eqref{eq:appendix-normalized-Z-Gram} and
\eqref{eq:appendix-normalized-correction-Gram} gives (i) with
$\kappa=(R_0^2-R^2)/(1-(R^\perp)^2)>0$.
Conversely, under (i), comparison of the real parts fixes this value of
$\kappa$, and comparison of the imaginary parts gives
$-\kappa M'=\kappa M$, hence $M'=-M$.

\emph{(ii) $\Longleftrightarrow$ $M'=-M$.}
Since $R_0>R$, the off-diagonal blocks in
Eq.~\eqref{eq:appendix-squared-commutation-blocks} vanish precisely when
$M'=-M$. In this case, $(M')^2=M^2$ gives $(R^\perp)^2=R^2$,
so both diagonal blocks equal $-R_0^2I_2$. This proves the equivalence.
\end{proof}

\section{Qutrit models in different regions of Figure~\ref{fig:model-classes}}
\label{app:qutrit-model-classes}

We construct five two-parameter models that share the same state at the origin
and differ only in their SLD operators there. In the computational basis
$\{|0\rangle,|1\rangle,|2\rangle\}$ of $\Hcal=\CC^3$, set
\begin{equation}
  \rho:=\tfrac16\operatorname{diag}(3,2,1),
  \qquad A:=\operatorname{diag}(1,-1,-1).
  \label{eq:qutrit-state}
\end{equation}
For $(j,k)\in\{(0,1),(1,2)\}$, define
\begin{equation}
  X_{jk}:=|j\rangle\langle k|+|k\rangle\langle j|,
  \qquad Y_{jk}:=-\ii\bigl(|j\rangle\langle k|-|k\rangle\langle j|\bigr).
  \label{eq:qutrit-operators}
\end{equation}
These four operators and $A$ are Hermitian and have zero mean in $\rho$.
The relation $[A,\rho]=0$ implies $\Dcal_\rho(A)=0$.
Writing $\lambda_j:=\langle j|\rho|j\rangle$, we obtain
$\Dcal_\rho(|j\rangle\langle k|)=-\ii\tfrac{\lambda_j-\lambda_k}{\lambda_j+\lambda_k}|j\rangle\langle k|$
from Eq.~\eqref{eq:commutation-operator}. Thus
\begin{equation}
  \begin{aligned}
    \Dcal_\rho(X_{01})&=\tfrac15Y_{01},&
    \Dcal_\rho(Y_{01})&=-\tfrac15X_{01},\\
    \Dcal_\rho(X_{12})&=\tfrac13Y_{12},&
    \Dcal_\rho(Y_{12})&=-\tfrac13X_{12}.
  \end{aligned}
  \label{eq:qutrit-commutation}
\end{equation}

Let $L_1,L_2$ be linearly independent Hermitian operators satisfying
$\Tr\{\rho L_a\}=0$ for $a=1,2$. Consider the model
\begin{equation}
  \Mcal:=\left\{
    \rho_{\thetab}=\rho+\sum_{a=1}^2\theta^a\mathbb{J}_\rho^{(0)}(L_a)
    \ \middle|\ \thetab\in\Theta
  \right\},
  \label{eq:qutrit-model}
\end{equation}
where $\Theta\subset\RR^2$ is a sufficiently small open neighborhood of
$\thetab_0=(0,0)^{\mathsf T}$. Since $\rho$ is positive definite,
$\rho_{\thetab}$ remains positive definite near the origin.
Moreover, taking the trace in Eq.~\eqref{eq:qutrit-model} gives
$\Tr\{\rho_{\thetab}\}=\Tr\{\rho\}+\sum_{a=1}^2\theta^a\Tr\{\rho L_a\}=1$.
By construction,
$\rhoth=\rho$ and $\SLD{a}=L_a$ for $a=1,2$.
Table~\ref{tab:qutrit-model-classes} lists the five choices of $L_1,L_2$.

\begin{table}[!htb]
  \centering
  \caption{Two-parameter qutrit models at $\thetab_0=\vct{0}$.
    The conditions $R=0$
    and $R^\perp=0$ characterize asymptotically classical models and models
    satisfying the hypothesis of Proposition~\ref{prop:weak-complement-reduction},
    respectively. A check mark ($\checkmark$) indicates that the condition
    holds and a cross ($\times$) that it fails.}
  \label{tab:qutrit-model-classes}
  \renewcommand{\arraystretch}{1.18}
  \begin{tabular}{@{}cllccc@{}}
    \hline
    Model & $L_1$ & $L_2$ & $\dim_{\RR}\tTth$ & $R=0$ & $R^\perp=0$\\
    \hline
    1 & $X_{01}$        & $A$               & 3 & $\checkmark$ & $\checkmark$\\
    2 & $X_{01}$        & $A+Y_{01}$        & 3 & $\times$     & $\checkmark$\\
    3 & $X_{01}$        & $X_{12}$          & 4 & $\checkmark$ & $\checkmark$\\
    4 & $X_{01}+X_{12}$ & $Y_{01}-Y_{12}$   & 4 & $\checkmark$ & $\times$\\
    5 & $X_{01}+X_{12}$ & $A+Y_{01}-Y_{12}$ & 5 & $\checkmark$ & $\times$\\
    \hline
  \end{tabular}
\end{table}

A model in Table~\ref{tab:qutrit-model-classes} is
asymptotically classical ($R=0$) if and only if $\Tr\{\rho[L_1,L_2]\}=0$
(see Eq.~\eqref{eq:asymptotic-classicality}). Using the definitions in
Eqs.~\eqref{eq:qutrit-state} and~\eqref{eq:qutrit-operators}, we obtain
\begin{equation}
  \begin{aligned}
    \Tr\{\rho[X_{01},Y_{01}]\}&=\Tr\{\rho[X_{12},Y_{12}]\}=\tfrac{\ii}{3},\\
    \Tr\{\rho[X_{01},Y_{12}]\}&=\Tr\{\rho[X_{12},Y_{01}]\}
      =\Tr\{\rho[X_{01},X_{12}]\}=0.
  \end{aligned}
  \label{eq:qutrit-commutators}
\end{equation}
Since $A$ commutes with $\rho$,
$\Tr\{\rho[A,B]\}=\Tr\{[\rho,A]B\}=0$ for all $B$.
Only model~2 has $R\ne0$.

\emph{Models 1 and 2.}
Recall that $\tTth$ is the minimal $\Dcal_\rho$-invariant
extension of $\Tth$ (see Eq.~\eqref{eq:minimal-invariant-extension}).
Equation~\eqref{eq:qutrit-commutation} gives
$\tTth=\spn_{\RR}\{X_{01},Y_{01},A\}$.
Hence $\dim_{\RR}\tTth=3$ and $R^\perp=0$ by
Corollary~\ref{cor:three-dimensional-extension}.

\emph{Model 3.}
Here $\tTth=\spn_{\RR}\{X_{01},Y_{01},X_{12},Y_{12}\}$.
Since $Y_{01}$ and $Y_{12}$ are SLD-orthogonal to $\Tth$,
$\Tth^\perp=\spn_{\RR}\{Y_{01},Y_{12}\}$.
Equation~\eqref{eq:qutrit-commutation} gives
$\Dcal_\rho(\Tth^\perp)\subseteq\Tth$, which is equivalent to $R^\perp=0$.

\emph{Models 4 and 5.}
In both models, Eq.~\eqref{eq:qutrit-commutation} gives
\begin{equation}
  L_1=X_{01}+X_{12},\qquad
  \Dcal_\rho^2(L_1)=-\tfrac1{25}X_{01}-\tfrac19X_{12}.
  \label{eq:qutrit-second-iterate}
\end{equation}
Thus $\tTth$ contains $X_{01},X_{12}$ and hence also
$Y_{01},Y_{12}$. These four operators form a basis of $\tTth$ in
model~4 and, together with $A$, in model~5.
We prove by contradiction that $R^\perp>0$ in both cases.
Suppose that $R^\perp=0$, or equivalently, $\Dcal_\rho(\Tth^\perp)\subseteq\Tth$.
Both models satisfy $R=0$, which by Eq.~\eqref{eq:commutation-commutator}
is equivalent to $\Dcal_\rho(\Tth)\subseteq\Tth^\perp$.
Hence $\Dcal_\rho^2(\Tth)\subseteq\Tth$, but Eq.~\eqref{eq:qutrit-second-iterate}
gives $\Dcal_\rho^2(L_1)\notin\Tth$.

By Eq.~\eqref{eq:qutrit-commutation}, the eigenvalues of
$\Dcal_\rho^2|_{\tTth}$ include $-1/25$ in all five models, $0$ in
models 1, 2, and 5, and $-1/9$ in
models~3--5. Thus none satisfies condition~(ii) of
Proposition~\ref{prop:full-Gram-geometry}.

\end{document}